\documentclass[dvipsnames,a4paper,12pt,reqno]{amsart}

\usepackage{layout}
\usepackage[T1]{fontenc}
\usepackage[english]{babel}
\usepackage[utf8]{inputenc}
\usepackage{amsmath,amssymb,amsthm,amsfonts,amstext,amsopn,amsxtra,dsfont,mathrsfs,esint,enumitem,bookmark,mathtools,yhmath}
\usepackage{bbm}
\usepackage[capitalise]{cleveref}
\hypersetup{linktocpage=true}
\usepackage{hyphenat}
\usepackage{microtype}
\usepackage[headings]{fullpage}

\usepackage{comment}

\theoremstyle{plain}
\newtheorem{theorem}{Theorem}
\newtheorem{lemma}[theorem]{Lemma}
\newtheorem{proposition}[theorem]{Proposition}
\newtheorem{corollary}[theorem]{Corollary}

\theoremstyle{definition}

\newcommand\xqed[1]{%
	\leavevmode\unskip\penalty9999 \hbox{}\nobreak\hfill\quad\hbox{#1}%
}
\newcommand\remarkend{\xqed{$\triangle$}}

\makeatletter
\def\@endtheorem{\remarkend\endtrivlist\@endpefalse }
\makeatother
\theoremstyle{remark}

\makeatletter
\def\@endtheorem{\endtrivlist\@endpefalse }
\makeatother

\crefname{theorem}{Theorem}{Theorems}
\crefname{lemma}{Lemma}{Lemmas}
\crefname{proposition}{Proposition}{Propositions}
\crefname{corollary}{Corollary}{Corollaries}
\crefname{definition}{Definition}{Definitions}
\crefname{assumption}{Assumption}{Assumptions}
\crefname{remark}{Remark}{Remarks}
\crefname{conjecture}{Conjecture}{Conjectures}

\crefname{subsection}{subsection}{subsections}
\crefname{subsubsection}{subsection}{subsections}

\newcommand{\asym}{\textmd{\normalfont a}}
\newcommand{\TF}{\textmd{\normalfont TF}}
\newcommand{\kF}{k_{\textmd{\normalfont F}}}

\renewcommand{\d}[1]{\ensuremath{\operatorname{d}\!{#1}}}

\newcommand{\dc}{\d{c}}
\newcommand{\dr}{\d{r}}

\newcommand{\du}{\d{u}}

\newcommand{\dx}{\d{x}}
\newcommand{\dy}{\d{y}}
\newcommand{\dz}{\d{z}}

\renewcommand{\epsilon}{\varepsilon}
\renewcommand{\phi}{\varphi}

\newcommand{\Tr}{\operatorname{Tr}}
\renewcommand{\Re}{\operatorname{Re}}

\newcommand{\Supp}{\operatorname{Supp}}

\newcommand{\dist}{\operatorname{dist}}

\newcommand{\1}{\mathds{1}}

\newcommand{\cC}{\mathcal{C}}

\newcommand{\cI}{\mathcal{I}}

\newcommand{\cN}{\mathcal{N}}
\newcommand{\cO}{\mathcal{O}}

\newcommand{\bbB}{\mathbb{B}}

\newcommand{\bbR}{\mathbb{R}}
\newcommand{\bbS}{\mathbb{S}}

\newcommand{\bbBd}{{\mathbb{B}^d}}
\newcommand{\bbRd}{{\mathbb{R}^d}}
\newcommand{\bbRdN}{{\mathbb{R}^{dN}}}
\newcommand{\bbSd}{{\mathbb{S}^{d-1}}}
\newcommand{\bbZd}{{\mathbb{Z}^d}}

\newcommand{\ui}{\mathbf{i}}
\newcommand{\ii}{\infty}

\newcommand{\bfx}{\mathbf{x}}
\newcommand{\bfy}{\mathbf{y}}

\newcommand{\bfxN}{\bfx_N}
\newcommand{\bfyM}{\bfy_M}

\newcommand{\dxN}{\d{\bfxN}}

\newcommand{\bfI}{\mathbf{I}}

\newcommand{\bfR}{\mathbf{R}}

\newcommand{\bfRL}{{\bfR_L}}

\newcommand{\bfalpha}{{\boldsymbol{\alpha}}}
\newcommand{\bfbeta}{{\boldsymbol{\beta}}}

\newcommand{\loc}{\textmd{\normalfont loc}}

\renewcommand{\complement}{\textmd{\normalfont c}}

\newcommand\mydots{\ifmmode\mathellipsis\else.\kern-0.08em.\kern-0.08em.\fi}

\allowdisplaybreaks[4]

\DeclareUnicodeCharacter{2217}{*}

\usepackage{csquotes}
\usepackage[backend=bibtex,sorting=nty,citestyle=numeric-comp,bibstyle=ieee,maxbibnames=99,doi=false,isbn=false,url=false,eprint=false,dashed=true]{biblatex}
\AtEveryBibitem{\clearfield{month}}
\AtEveryBibitem{\clearfield{day}}
\usepackage{graphicx}
\usepackage{caption}
\usepackage{subcaption}

\usepackage[table,xcdraw,dvipsnames,x11names]{xcolor}

\usepackage{xinttools}
\usepackage{tikz}
\usetikzlibrary{shapes.geometric}
\usetikzlibrary{calc}
\usetikzlibrary{arrows}
\usetikzlibrary{math}
\usepackage{tkz-tab}

\usepackage{ifthen}

\usepackage{standalone}

\usepackage{pgfplots}
\pgfplotsset{compat=1.15}
\usepackage{mathrsfs}
\usetikzlibrary{arrows}

\usepackage{hyperref}
\hypersetup{bookmarksdepth=3}
\title[Critical fermionic Hardy inequalities]{Critical fermionic Hardy inequalities}
\author[F. L. A. Visconti]{François L. A. Visconti}
\address{Institute of Science and Technology Austria, Am Campus 1, 3400 Klosterneuburg, Austria}
\email{francois.visconti@ista.ac.at}

\begin{document}
	\maketitle

	\begin{abstract}
		For spinless fermions in dimension $d \geq 1$, we study the large-$N$ behaviour of the optimal constant $\kappa_N$ in the Hardy inequality
		\begin{equation*}
			\sum_{i = 1}^N(-\Delta_i)^{s} \geq \sum_{1 \le i < j \leq N}\dfrac{\kappa_N}{\vert x_i - x_j\vert^{2s}}.
		\end{equation*}
		Our main interest is the critical case $s = \frac{d}{2}$, where we prove that $(\ln N)\kappa_N$ converges to $2dc_d^\TF/\vert\bbSd\vert$ as $N \rightarrow\ii$. In dimension two, this proves a conjecture of Frank, Hoffmann-Ostenhof, Laptev and Solovej \cite{FrankHofLapSol24}, and matches an independent result of Schulz \cite{Schulz2026}. In addition, for supercritical exponents $\frac{d}{2} < s < \frac{d + 2}{2}$, we prove that $\kappa_N$ has a positive limit, though we are not able to determine its value. The subcritical case $0 < s < \frac{d}{2}$ with $s \leq 1$ was studied by Frank, Hoffmann-Ostenhof, Laptev and Solovej \cite{FrankHofLapSol24}, following the seminal work of Lieb and Yau \cite{LiebYau87} on the Chandrasekhar theory of gravitational collapse.
	\end{abstract}
	
	\tableofcontents
	
	\section{Introduction and main result}
	
	\label{sec:introduction_main_result}
	
	Hardy inequalities are fundamental tools across many areas of mathematics, including the theory of partial differential equations, harmonic analysis, spectral theory and mathematical physics. For $d \geq 3$, an archetypal form of the Hardy inequality reads
	\begin{equation}
		\label{eq:hardy}
		\int_{\bbR^d}\dx\vert\nabla \varphi(x)\vert^2 \geq \dfrac{(d - 2)^2}{4}\int_{\bbR^d}\dx\dfrac{\vert \varphi(x)\vert^2}{\vert x\vert^2},
	\end{equation}
	for any $\varphi\in H^1(\bbRd)$, the Sobolev space. This is a special case of the more general Hardy-type inequality
	\begin{equation}
		\label{eq:hardy_fractional}
		\int_{\bbR^d}\dx\vert(-\Delta)^{s/2} \varphi(x)\vert^2 \geq c_{d,s}\int_{\bbR^d}\dx\dfrac{\vert \varphi(x)\vert^2}{\vert x\vert^{2s}}
	\end{equation}
	that holds for any $\varphi\in H^s(\bbRd)$, with $0 < s < \frac{d}{2}$. Here, $(-\Delta)^s$ denotes the operator that acts in Fourier space as multiplication by $\vert\xi\vert^{2s}$, and $H^s(\bbRd)$ denotes the corresponding Sobolev space. The sharp constant in \eqref{eq:hardy_fractional} was first found by Herbst \cite{Herbst77}, and later independently by Beckner \cite{Beckner95} and Yafaev \cite{Yafaev99}. There are many other forms of the Hardy inequality, and we refer to the survey paper by Davies \cite{Davies99} and the books by Maz'ya \cite{Mazya11} and Opic and Kufner \cite{OpicKuf90} for more information.
		
	In this paper, we study \textit{fermionic many-particle Hardy inequalities}. Namely, we are interested in the optimal constant $\kappa_N^{(d,s)}$ in the inequality
	\begin{equation}
		\label{eq:hardy_many_particle_fermionic}
		\sum_{i = 1}^N\langle\Psi,(-\Delta_i)^s\Psi\rangle \geq \kappa_N^{(d,s)}\sum_{1 \leq i<j\leq N}\langle\Psi,\vert x_i - x_j\vert^{-2s}\Psi\rangle
	\end{equation}
	restricted to \textit{antisymmetric $N$-body wavefunctions}, that is, to functions $\Psi\in H^s(\bbRdN)$ that satisfy
	\begin{equation}
		\label{eq:antisymmetry}
		\Psi(x_1,\dots,x_i,\dots,x_j,\dots,x_N) = -\Psi(x_1,\dots,x_j,\dots,x_i,\dots,x_N),
	\end{equation}
	for a.e. $\bfxN = (x_1,\dots,x_N)\in\bbRdN$ and for all $1\leq i < j\leq N$. More precisely, we seek to determine the asymptotic behaviour of $\kappa_N^{(d,s)}$ as $N \rightarrow \ii$ for fixed $d$.  Lieb and Yau treated $d = 3, s= \frac{1}{2}$ as part of their study of the Chandrasekhar theory of gravitational collapse \cite{LiebYau87}, following earlier work by Lieb and Thirring \cite{LiebThi84}. Later, Frank, Hoffmann-Ostenhof, Laptev and Solovej generalised their result to the range $0 < s < \frac{d}{2}$ with $s \leq 1$ \cite{FrankHofLapSol24}. Specifically, they proved that $N^{1 - \frac{2s}{d}}\kappa_N^{(d,s)}$ admits a positive limit as $N \rightarrow \ii$ and that it is characterised by a variational problem for functions on $\bbRd$. Furthermore, the case without antisymmetry was studied by M. and T. Hoffmann-Ostenhof, Laptev and Tidblom \cite{HoffmannHofLapTid08}, and subsequently in \cite{FrankHofLapSol24}. Denote by $\beta_N^{(d,s)}$ the optimal constant in the inequality \eqref{eq:hardy_many_particle_fermionic} \textit{without} antisymmetry restriction. The authors of \cite{FrankHofLapSol24} proved that, for $0 < s < \frac{d}{2}$ with $s \leq 1$, the quantity $N\beta_N^{(d,s)}$ admits a positive limit as $N\rightarrow\ii$, which is again characterised by a variational problem.
	
	Our primary objective is to determine the asymptotic behaviour of $\kappa_N^{(d,s)}$ in the critical case $s = \frac{d}{2}$. Namely, we prove that $(\ln N)\kappa_N^{(d,d/2)}$ has a positive and finite limit, thereby confirming and generalising a conjecture of Frank, Hoffmann-Ostenhof, Laptev and Solovej \cite{FrankHofLapSol24}. In two dimensions, this matches an independent result of Schulz \cite{Schulz2026}. Moreover, for $\frac{d}{2} < s < \frac{d + 2}{2}$, we prove that $\kappa_N^{(d,s)}$ converges to a positive constant, though we are not able to determine the precise limit.
		
	To state our main result, we introduce the Thomas--Fermi constant
	\begin{equation}
		\label{eq:thomas_fermi_constant}
		c_d^\TF = (4\pi)^{\frac{d}{2}}\Gamma(\tfrac{d}{2} + 1)/2
	\end{equation}
	and we denote by $\vert \bbSd\vert = 2\pi^{d/2}/\Gamma(\frac{d}{2})$ the surface area of the unit sphere in $\bbRd$. Moreover, we define the sharp constant in \eqref{eq:hardy_many_particle_fermionic} by the variational formula
	\begin{equation}
		\label{eq:hardy_quotient}
		\kappa_N^{(d,s)} = \inf_{\Psi\in H_\asym^s(\bbRdN)}\dfrac{\sum_{i = 1}^N\langle\Psi,(-\Delta_i)^s\Psi\rangle}{\sum_{1 \leq i<j\leq N}\langle\Psi,\vert x_i - x_j\vert^{-2s}\Psi\rangle}.
	\end{equation}
	Here, $H_\asym^s(\bbRdN)$ denotes the subset of $H^s(\bbRdN)$ satisfying \eqref{eq:antisymmetry}. Our main result is the following.
	
	\begin{theorem}
		\label{th:main_theorem}
		Let $d \geq 1$. Then,
		\begin{equation}
			\label{eq:sharp_constant_convergence_critical}
			\lim_{N\rightarrow\infty}(\ln N)\kappa_N^{(d,d/2)} = \dfrac{2dc_d^\TF}{\vert\bbS^{d-1}\vert}.
		\end{equation}
		Moreover, for any $\frac{d}{2} < s < \frac{d + 2}{2}$, the quantity $\kappa_N^{(d,s)}$ obeys
		\begin{equation}
			\label{eq:sharp_constant_convergence_supercritical}
			\lim_{N\rightarrow\ii}\kappa_N^{(d,s)} = a_{d,s},
		\end{equation}
		for some positive constant $a_{d,s}$ depending only on $d$ and $s$.
	\end{theorem}
	
	\begin{enumerate}[label=(\alph*)]
		\item For $d = 2$, the right-hand side of \eqref{eq:sharp_constant_convergence_critical} equals $4$. The corresponding upper bound was proved in \cite[Appendix B]{FrankHofLapSol24}, where it was conjectured that there is equality in the limit. This limit was also obtained independently by Schulz \cite{Schulz2026}.
		\item The convergence \eqref{eq:sharp_constant_convergence_supercritical} results from two facts about $\kappa_N^{(d,s)}$: it is nonincreasing in $N$ and bounded from below by a positive constant. The former is proved using trial states with spectator particles sent to infinity. The latter is obtained by following the analysis of \cite[Appendix A]{FrankHofLapSol24} using also Proposition~\ref{prop:domination_nearest_neighbour_attraction}. Finding the precise value of the supercritical limit remains \textit{open} except when  $d = s = 1$, in which case $\kappa_N^{(1,1)} = \frac{1}{2}$ for any $N \geq 2$ \cite{HoffmannHofLapTid08}.
		\item Some arguments for \eqref{eq:sharp_constant_convergence_critical} extend beyond the critical case $s = \frac{d}{2}$. We state these arguments throughout their range of validity because they may help identify the supercritical limit.
		\item We follow the overall proof strategy of \cite{FrankHofLapSol24,LiebYau87} from the subcritical case $0 < s < \frac{d}{2}$.	We explain below how the argument changes at the critical exponent. Moreover, Propositions~\ref{prop:tf_approximation_adaptive}~and~\ref{prop:domination_nearest_neighbour_attraction} extend the two estimates for which \cite{FrankHofLapSol24} assumed $s \leq 1$. The first estimate had already been extended to the range $0 < s < \frac{d}{2}$ in \cite[Equation (15)]{DuongNam25}; we extend it to $0 < s < \frac{d + 2}{2}$. 
		\item It is essential that the fermions are spinless for $\frac{d}{2} \leq s$, whereas spin could be taken into account in \cite{FrankHofLapSol24,LiebYau87}. Indeed, if $\frac{d}{2} \leq s$, there is no reason for the quantity
		\begin{equation*}
			\sum_{i<j}\sum_\sigma\int_{\bbRdN}\dxN\dfrac{\vert\Psi(\bfxN;\sigma)\vert^2}{\vert x_i - x_j\vert^{2s}}
		\end{equation*}
		to be finite whenever $\Psi$ has two or more spin states. Here, the $\sigma$-sum denotes the sum over spin configurations.
	\end{enumerate}
	
	Antisymmetry is essential to the positivity of $\kappa_N^{(d,s)}$ in the range $\frac{d}{2} \leq s < \frac{d + 2}{2}$. In fact, it is well-known that when $s \geq \frac{d}{2}$, the usual Hardy inequality \eqref{eq:hardy_fractional}, which played a crucial role in \cite{FrankHofLapSol24}, breaks down. Nonetheless, as observed by Birman in the classic paper \cite{Birman66}, the Hardy inequality \eqref{eq:hardy} holds in any dimension and with an improved constant when restricted to odd functions; see also \cite[Proposition 4.5]{HoffmannHofLapTid08} and \cite[Lemma 2.4]{EkholmFra06}. This was generalised to the fractional Laplacian by Yafaev \cite{Yafaev99}, who proved the sharp inequality
	\begin{equation}
		\label{eq:hardy_odd_functions}
		\int_{\bbRd}\dx\vert(-\Delta)^{s/2}\varphi(x)\vert^2 \geq C_{d,s}\int_{\bbRd}\dx\dfrac{\vert \varphi(x)\vert^2}{\vert x\vert^{2s}},
	\end{equation}
	for any odd function $\varphi\in H^s(\bbRd)$, with $0 < s < \frac{d + 2}{2}$. As observed in \cite[Theorem~2.8]{HoffmannHofLapTid08}, using centre of mass coordinates, this inequality directly implies the lower bound $\kappa_N^{(d,s)} \gtrsim N^{-1}$. However, this does not capture the correct asymptotic behaviour in $N$.
	
	The limit \eqref{eq:sharp_constant_convergence_critical} can be thought of as a combined mean-field and semiclassical limit. For Coulomb systems, this is usually referred to as the Thomas--Fermi approximation, and was first made rigorous by Lieb and Simon \cite{LiebSim77}; their proof was later simplified by means of coherent states \cite{Lieb81,Thirring81} and the Lieb--Thirring inequality \cite{Lieb81,LiebThi05}, which plays an important role in the proofs of \cite{FrankHofLapSol24,LiebYau87} and also in ours. We refer to \cite{FournaisLewSol18} for a recent study on such combined limits for general systems.
	
	In comparison with \cite{FrankHofLapSol24,LiebYau87}, however, there is an important conceptual difference in our case. Naively, the Thomas--Fermi approximation suggests replacing the numerator and denominator of \eqref{eq:hardy_quotient} by
	\begin{equation*}
		c_d^\TF\int\rho^2 \quad \textmd{and} \quad \dfrac{1}{2}\iint\dfrac{\rho(y)\rho(z)}{\vert y - z\vert^d},
	\end{equation*}
	respectively, where $\rho$ denotes the density of $\Psi$. Although this replacement by density functionals gives the correct intuition in the subcritical case, it fails in the critical case because the second term, usually referred to as the \textit{direct term}, is infinite. To solve this issue, we must take into account an additional effect called the \textit{exchange hole} (see e.g. \cite{GirvinKun19}). The idea is that the two-particle density $\rho^{(2)}(y,z)$ of $\Psi$ vanishes around $y = z$ due to the antisymmetry \eqref{eq:antisymmetry}. This suggests interpreting the direct term as an integral away from the diagonal $y = z$, which mitigates the logarithmic divergence. This is precisely what is done in the upper bound: we use an approximate free Fermi gas trial state, and restrict the direct term to $\vert y - z\vert \geq \kF^{-1}$, where $\kF$ denotes the Fermi radius.
	
	The Hardy quotient \eqref{eq:hardy_quotient} presents a difficulty that does not arise in the analysis of \cite{FournaisLewSol18} or \cite{LiebSim77}. Namely, the ratio between the kinetic and interaction energies is scale invariant so there is no natural length scale to work with. This problem was addressed by Lieb and Yau \cite{LiebYau87}, following the earlier work of Lieb and Thirring \cite{LiebThi84}, using the Lévy-Leblond method \cite{Levy‐Leb69}; this was also used later in \cite{FrankHofLapSol24,FournaisLewSol18,LiebYau88}. The idea behind it is to divide the $N$ particles into two groups, which we call "electrons" and "nuclei". This way, for fixed nuclear positions, the distance from an electron to the nearest nucleus provides a local length scale. Compared to \cite{FrankHofLapSol24,LiebYau87,LiebYau88}, where the nuclei could essentially be treated as classical particles, it is necessary for us to keep in mind that they are in fact quantum. The main reason is that we will use \eqref{eq:hardy_odd_functions} to discard configurations where electrons are too close to nuclei, which requires both particles to have a kinetic energy. This can be understood as a consequence of the exchange hole. Finally, the construction also involves an additional free parameter that corresponds to the ratio of nuclear to electronic charge.
	
	\subsection*{Organisation of the paper.} Section~\ref{sec:notation_preliminaries} fixes notation and recalls preliminary results. Section~\ref{sec:lower_bound} combines an electrostatic inequality with a rigorous implementation of the Thomas--Fermi approximation to prove a sharp lower bound. The electrostatic inequality is proved in Section~\ref{sec:electrostatic_and_thomas_fermi} alongside an important component of the Thomas--Fermi approximation: a local averaging. The errors are bounded using an estimate on nearest neighbour interactions, whose proof is given in Section~\ref{sec:domination_nearest_neighbour_interactions}. Finally, in Section~\ref{sec:upper_bound} we generalise the sharp upper bound of \cite{FrankHofLapSol24} to all dimensions. 
	
	\subsection*{Acknowledgments.} The author thanks P. T. Nam and R. Seiringer for valuable discussions. This work was partly funded by the Deutsche Forschungsgemeinschaft (DFG, German Research Foundation) through the TRR 352 Project ID 47090307 and by the European Research Council through the ERC CoG RAMBAS Project Nr. 101044249.
	
	\section{Notation and preliminaries}
	
	\label{sec:notation_preliminaries}
	
	We write $a \lesssim b, a \simeq b$ and $a \gtrsim b$ to denote implicit multiplicative constants, and we use $C$ to denote generic constants. These constants may differ from line to line and, unless stated otherwise, they shall depend only on $d$ and $s$. Also, we often differentials like $\dx$, when integration variables are clear. Likewise, integrals without a specified domain are over $\bbRd$. 
		
	\subsection{Fractional Sobolev spaces and fractional Laplacian}
	
	For a given function $u$, we use the Fourier transform convention
	\begin{equation*}
		\hat{u}:\xi\in\bbRd \longmapsto (2\pi)^{-d/2}\int_{\bbR^d}\d{}xe^{-\ui\xi\cdot x}u(x).
	\end{equation*}
	
	Given a smooth domain $\Omega \subset \bbRd$, define the operator $(-\Delta)_{\vert\Omega}^s$ on $L^2(\Omega)$ via the closed quadratic form with domain $H^s(\Omega)$ given by
	\begin{equation}
		\label{eq:fractional_Laplacian_quadratic_form_integer_power}
		\langle u,(-\Delta)_{\vert\Omega}^su\rangle = \sum_{\vert \bfalpha\vert = m}\dfrac{m!}{\bfalpha!}\int_\Omega\dx\vert\partial^\bfalpha u(x)\vert^2
	\end{equation}
	when $s = m$ with $m\in\{0,1,2,\dots\}$, and
	\begin{equation}
		\label{eq:fractional_Laplacian_quadratic_form_general_power}
		\langle u,(-\Delta)_{\vert\Omega}^su\rangle = \cC_{d,\sigma}\sum_{\vert\bfalpha\vert = m}\dfrac{m!}{\bfalpha!}\iint_{\Omega\times\Omega}\dx\dy\dfrac{\vert \partial^\bfalpha u(x) - \partial^\bfalpha u(y)\vert^2}{\vert x - y\vert^{d + 2\sigma}}
	\end{equation}
	when $s = m + \sigma$ with $m\in\{0,1,2,\dots\}$ and $0 < \sigma < 1$. Here, the constant $\cC_{d,\sigma}$ is given by
	\begin{equation*}
		\cC_{d,\sigma} = \dfrac{2^{2\sigma - 1}}{\pi^{d/2}}\dfrac{\Gamma(\frac{d}{2} + \sigma)}{\vert\Gamma(-\sigma)\vert},
	\end{equation*}
	and the sums are taken over multi-indices $\bfalpha = (\alpha_1,\dots,\alpha_d)\in\{0,1,2,\dots\}^d$ with
	\begin{equation*}
		\vert\bfalpha\vert = \alpha_1 + \dots + \alpha_d, \quad \bfalpha! = \alpha_1!\dots\alpha_d! \quad \textmd{and} \quad \partial^\bfalpha = \partial_{x_1}^{\alpha_1}\cdots\partial_{x_d}^{\alpha_d}.
	\end{equation*}
	Moreover, we denote by $\Vert \cdot\Vert_{\dot{H}^s(\Omega)}$ and $\Vert \cdot\Vert_{H^s(\Omega)}$ the seminorm and norm induced by the quadratic forms $(-\Delta)_{\vert\Omega}^s$ and $1 + (-\Delta)_{\vert\Omega}^s$, respectively. We write \(H^s(\mathbb R^d)\) fo
	
	For $\Omega = \bbRd$, the operator $(-\Delta)_{\vert\Omega}^s$ is the Fourier multiplier with symbol $\vert\xi\vert^{2s}$; see for example \cite[Section 3.2]{LundholmNamPor16} and \cite[Lemma 3.1]{FrankLieSei08}. In that case, we will often omit $\bbRd$ from the norm subscripts. We write $H^s(\bbRd)$ for the subset of $L^2(\bbRd)$ with finite $H^s$ norm. Lastly, we denote by $H_\asym^s(\bbRdN)$ the restriction of this space to functions satisfying \eqref{eq:antisymmetry}.

	\subsection{Density and reduced density matrix}
	
	Given an $L^2$-normalised wavefunction $\Psi\in L_\asym^2(\bbRdN)$, define its density $\rho$ and reduced density matrix $\gamma$ by
	\begin{equation}
		\label{eq:density}
		\rho(x) = N\int_{\bbR^{d(N - 1)}}\d{\bfx_{N - 1}}\vert\Psi(x,\bfx_{N - 1})\vert^2 \quad \textmd{and} \quad \gamma = N\Tr_{2\rightarrow N}\vert\Psi\rangle\langle\Psi\vert.
	\end{equation}
	The operator $\gamma$ is nonnegative and trace-class \cite{Simon79} with $\Tr\gamma = N$. Moreover, it obeys the well-known \textit{Pauli exclusion principle} $\gamma \leq \1$. We refer to \cite[Section 3.1.5]{LiebSei10} for more information.
	
	\section{Lower bound}
	
	\label{sec:lower_bound}
	
	This section is dedicated to proving the lower bound
	\begin{equation}
		\label{eq:sharp_constant_lower_bound}
		\liminf_{N\rightarrow\infty}(\ln N)\kappa_N^{(d,d/2)} \geq \dfrac{2dc_d^\TF}{\vert\bbS^{d-1}\vert}.
	\end{equation}
	As in  \cite{FrankHofLapSol24,LiebYau87}, the proof has three main ingredients: an electrostatic inequality, a rigorous implementation of the Thomas--Fermi approximation, and a nearest neighbour estimate to bound the remaining errors. These estimates are stated in Propositions~\ref{prop:electrostatic_inequality},~\ref{prop:tf_approximation_adaptive}~and~\ref{prop:domination_nearest_neighbour_attraction}, respectively, and will be put together using the Lévy-Leblond method in Subsection~\ref{subsec:proof_lower_bound_main_theorem}. Because of some significant conceptual differences compared to \cite{FrankHofLapSol24,LiebYau87}, the proofs are technically much more involved. Therefore, we postpone them to later sections to keep the exposition clear.
	
	Before providing the proof, we introduce some notation that will remain valid throughout this whole section. Write $N = M + L$. We denote the electron coordinates by $\bfyM = (y_1,\dots,y_M)$ and the nuclear coordinates by $\bfRL = (R_1,\dots,R_L)$. Given $\bfR_L = (R_1,\dots,R_L)\in\bbR^{dL}$ and $y\in\bbRd$, set
	\begin{equation}
		\label{eq:distance_electron_nearest_nucleus}
		\delta(y) = \min\{\vert y - R_k\vert: k = 1,\dots,L\}.
	\end{equation}
	Moreover, we introduce the Voronoi cell
	\begin{equation}
		\label{eq:voronoi_cell}
		\Gamma_k = \{y\in\bbRd: \vert y - R_k\vert \leq \vert y - R_\ell\vert, \textmd{ for all } \ell = 1,\dots,L, \ell \neq k\}.
	\end{equation}
		
	\begin{figure}[ht]
		\centering
		\resizebox{0.4\textwidth}{!}{%
			\def\biglen{20cm} 
\tikzset{
	half plane/.style={ to path={
			($(\tikztostart)!.5!(\tikztotarget)!#1!(\tikztotarget)!\biglen!90:(\tikztotarget)$)
			-- ($(\tikztostart)!.5!(\tikztotarget)!#1!(\tikztotarget)!\biglen!-90:(\tikztotarget)$)
			-- ([turn]0,2*\biglen) -- ([turn]0,2*\biglen) -- cycle}},
	half plane/.default={1pt}
}

\def\maxxy{4} 

\begin{tikzpicture}
	\def\pts{(0,0),(-2.7,2.1),(0.2,3.3),(3.1,1.7),(3.5,-3.1),(-0.9,-3.2),(-3.3,-0.5)};
	
	\begin{scope}
		\clip (-\maxxy,-\maxxy) rectangle (\maxxy,\maxxy);
		\fill[black] (0,0) circle (4*\biglen);
	\end{scope}
	
	\xintForpair #1#2 in \pts \do{
		\edef\pta{#1,#2}
		\begin{scope}
			\xintForpair \#3#4 in \pts \do{
				\edef\ptb{#3,#4}
				\ifx\pta\ptb\relax 
				\tikzstyle{myclip}=[];
				\else
				\tikzstyle{myclip}=[clip];
				\fi;
				\path[myclip] (#3,#4) to[half plane] (#1,#2);
			}
			\clip (-\maxxy,-\maxxy) rectangle (\maxxy,\maxxy); 
			
			\edef\nucleusnull{0,0}
			\ifx\pta\nucleusnull\relax
			\fill[white] (#1,#2) circle (4*\biglen); 
			\fill[fill=Red] (#1,#2) circle (3pt); 
			\else
			\fill[white] (#1,#2) circle (4*\biglen); 
			\fill[fill=black] (#1,#2) circle (3pt); 
			\fi
		\end{scope}
	}
	
	\pgfresetboundingbox
	\draw[black] (-\maxxy,-\maxxy) rectangle (\maxxy,\maxxy);
\end{tikzpicture}
		}
		\caption{The Voronoi cell $\Gamma_k$ associated with the nucleus ${\color{Red}R_k}$. For $y\in\Gamma_k$, the nearest-nucleus distance is $\delta(y) = \vert y - {\color{Red}R_k}\vert$.}
		\label{fig:voronoi_cells}
	\end{figure}
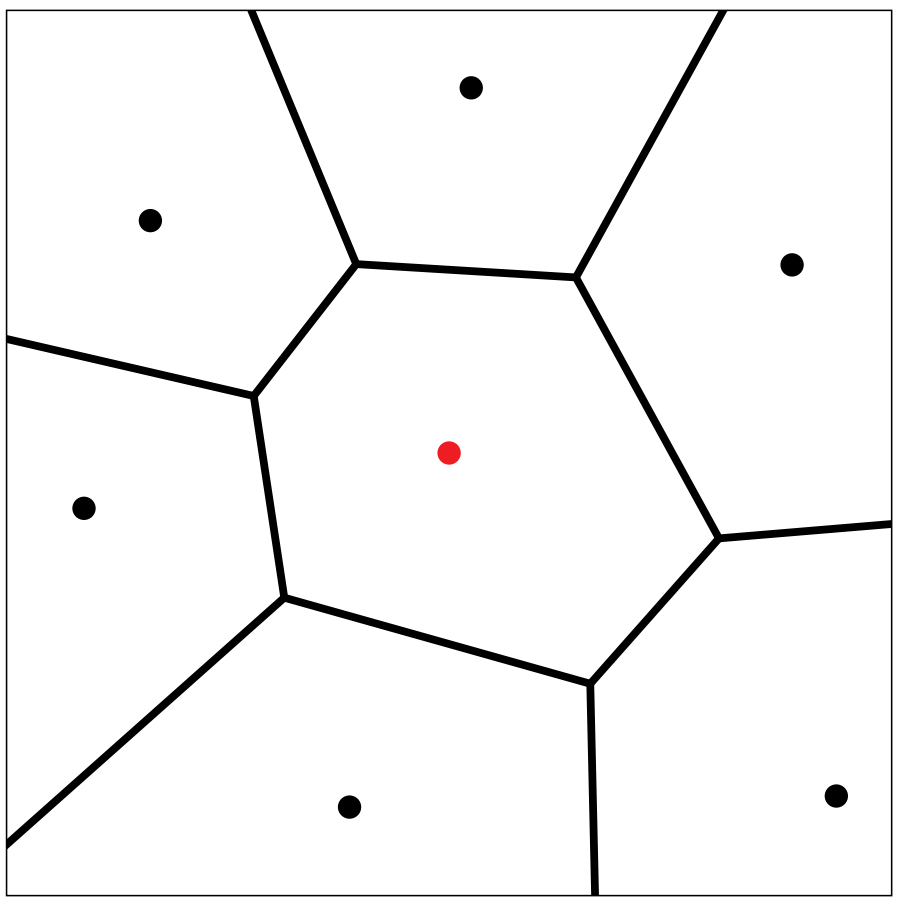
	
	\subsection{An electrostatic inequality}
	
	Given a positive function $\rho$ on $\bbRd$, define the \textit{truncated direct term}
	\begin{equation}
		\label{eq:truncated_direct_term}
		\tilde{D}(\rho) = \dfrac{1}{2}\iint_\Omega\dfrac{\rho(y)\rho(z)}{\vert y - z\vert^d},
	\end{equation}
	where $\Omega$ denotes the set
	\begin{equation}
		\label{eq:truncated_direct_term_set}
		\Omega = \{(y,z)\in\bbRd\times\bbRd: \vert y - z\vert \geq \max(\delta(y),\delta(z))/2\}.
	\end{equation}
	
	\begin{proposition}
		\label{prop:electrostatic_inequality}
		Let $d \geq 1$, $\bfR_L = (R_1,\dots,R_L)\in\bbR^{dL}$ and $Z > 0$. Then, for any positive function $\rho$ on $\bbRd$,
		\begin{equation}
			\label{eq:electrostatic_inequality}
			\sum_{k = 1}^L\int\dfrac{\rho(y)Z}{\vert y - R_k\vert^d} - \sum_{1 \leq k<\ell \leq L}\dfrac{Z^2}{\vert R_k - R_\ell\vert^d} - \tilde{D}(\rho) \lesssim \int\dfrac{\rho(y)Z}{\delta(y)^d} + \int\rho^2.
		\end{equation}
	\end{proposition}
	
	We prove Proposition~\ref{prop:electrostatic_inequality} in Subsection~\ref{subsec:proof_electrostatic_inequality}.
	
	The electrostatic inequality \eqref{eq:electrostatic_inequality} bears similarities with \cite[Equation (2.21)]{LiebYau87} and \cite[Proposition 3]{FrankHofLapSol24}, though with the crucial difference that the direct term \eqref{eq:truncated_direct_term} is restricted to the set $\Omega$. In fact, the electrostatic inequality of \cite{FrankHofLapSol24}, which is a generalisation of that of \cite{LiebYau87}, states that, for any $0 < s < \frac{d}{2}$,
	\begin{equation}
		\label{eq:electrostatic_inequality_subcritical}
		\sum_{k = 1}^L\int\dfrac{\rho(y)Z}{\vert y - R_k\vert^{2s}} - \sum_{1 \leq k<\ell \leq L}\dfrac{Z^2}{\vert R_k - R_\ell\vert^{2s}} - D(\rho) \lesssim \int\dfrac{\rho(y)Z}{\delta(y)^{2s}},
	\end{equation}
	where
	\begin{equation*}
		D(\rho) = \dfrac{1}{2}\iint_{\bbR^{2d}}\dfrac{\rho(y)\rho(z)}{\vert y - z\vert^{2s}}.
	\end{equation*}
	When $s \geq \frac{d}{2}$, the inequality \eqref{eq:electrostatic_inequality_subcritical} clearly breaks down since the Riesz potential $\vert\cdot\vert^{-2s}$ is no longer integrable around the origin. In contrast, this divergence is avoided in \eqref{eq:electrostatic_inequality} thanks to the restriction to the set $\Omega$, which does not contain the diagonal $y = z$. This can be viewed as a manifestation of the exchange hole discussed at the end of Section~\ref{sec:introduction_main_result}.
	
	Before we proceed with the rest of the proof of \eqref{eq:sharp_constant_lower_bound}, let us clarify what we strive to do. For simplicity, think of $\rho$ in \eqref{eq:electrostatic_inequality} as being the density of some $\Psi\in H_\asym^{d/2}(\bbR^{dM})$ and set
	\begin{equation}
		\label{eq:truncated_direct_term_set_far}
		\Omega_M = \{(y,z)\in\bbRd\times\bbRd: \vert y - z\vert \geq M^{1/d}\min(\delta(y),\delta(z))/2\},
	\end{equation}
	Now, split $\Omega \subset (\Omega \setminus \Omega_M)\cup\Omega_M$. On the one hand, using $\int\rho = M$ and the bound $\min(a,b)^{-d} \leq a^{-d} + b^{-d}$, the $\Omega_M$ part obeys
	\begin{equation}
		\label{eq:truncated_direct_term_far_bound}
		\dfrac{1}{2}\iint_{\Omega_M}\dfrac{\rho(y)\rho(z)}{\vert y - z\vert^d} \lesssim \dfrac{1}{M}\iint\dfrac{\rho(y)\rho(z)}{\delta(y)^d} \lesssim \int\dfrac{\rho(y)}{\delta(y)^d},
	\end{equation}
	which shows that it can be absorbed in the errors. On the other hand, as a consequence of the Cauchy--Schwarz inequality, the $\Omega\setminus\Omega_M$ part is bounded by
	\begin{equation}
		\label{eq:truncated_direct_term_close_bound}
		\dfrac{1}{2}\iint_{\Omega\setminus\Omega_M}\dfrac{\rho(y)\rho(z)}{\vert y - z\vert^d} \leq \dfrac{\vert\bbSd\vert}{2d}(\ln M)\int\rho^2.
	\end{equation}
	Moreover, the Thomas--Fermi approximation suggests replacing $\int\rho^2$ by the kinetic energy of $\Psi$ divided by the constant $c_d^\TF$. Thus, choosing $M$ such that $\ln M \sim \ln N$, this leads to \eqref{eq:sharp_constant_lower_bound} on the heuristic level. Making this approximation rigorous is highly nontrivial, and it is the object of Subsections~\ref{subsec:smearing_out_charges}~and~\ref{subsec:tf_approximation}.
	
	\subsection{Smearing out charges}
	
	\label{subsec:smearing_out_charges}
	
	With the purpose of rigorously implementing the Thomas--Fermi approximation, we wish to use coherent states in a similar way to \cite{FrankHofLapSol24,Lieb81,LiebYau87}; we refer to \cite[Sections 12.7-12.10]{LiebLos01} for a brief introduction. In the usual construction, the density $\rho$ gets replaced by a smeared density $\rho\ast\vert g\vert^2$, for some well--chosen fixed function $g$. Unfortunately, due to the restriction to $\Omega$ in \eqref{eq:truncated_direct_term}, it is not possible for us to work with a fixed function $g$. Instead, we will use a \textit{local average} adapted to $\delta$.
	
	\begin{proposition}[Local averaging]
		\label{prop:adaptive_smearing}
		Let $d \geq 1$ and let $\lambda$ be a positive $1$-Lipschitz function on $\bbRd$. Then, for any $0 < \eta < 1$, there exists a family $\{\chi_u\}_{u\in\bbRd}$ of smooth functions on $\bbRd$ that satisfies, for any $y\in\bbRd$ (respectively $u\in\bbRd$),
		\begin{equation}
			\label{eq:adaptive_smearing_normalisation}
			\int_\bbRd\du\vert \chi_u(y)\vert^2 = 1 \quad \textmd{and} \quad \int_\bbRd\dy\vert \chi_u(y)\vert^2 \leq 1 + \eta.
		\end{equation}
		In addition, this family satisfies, for any $u\in\bbRd$,
		\begin{equation}
			\label{eq:adaptive_smearing_support_and_regularity}
			\Supp\chi_u \subset B(u,\eta\lambda(u)) \quad \textmd{and} \quad \Vert \partial^\bfalpha \chi_u\Vert_\ii \lesssim \lambda(u)^{-d/2 -\vert\bfalpha\vert},
		\end{equation}
		for any multi-index $\bfalpha$. Here, the implicit constant depends neither on $u$ nor $\lambda$, though it depends on $\bfalpha$ and $\eta$. We call the family $\{\chi_u\}_u$ a \textbf{local averaging}.
	\end{proposition}
	
	The construction of the family $\{\chi_u\}_u$ is given in Subsection~\ref{subsec:local_averaging_construction} and bears similarities with that of \cite[Theorem 22]{SolovejSpi03}. We will repeatedly use the following observation that any positive $1$-Lipschitz continuous function $\lambda$ is such that, for any $y,u\in\bbRd$,
	\begin{equation}
		\label{eq:adaptive_smearing_contraction}
		\vert y - u\vert \leq \eta\lambda(u) \quad \textmd{implies} \quad \dfrac{1}{1 + \eta}\lambda(y) \leq \lambda(u) \leq \dfrac{1}{1 - \eta}\lambda(y).
	\end{equation}
	
	The next lemma shows that the density $\rho$ in $\tilde{D}(\rho)$ can be smeared out by means of a local averaging.
	
	\begin{lemma}[Smearing out charges]
		\label{lemma:smearing_out_charges}
		Make the same assumptions as in Proposition~\ref{prop:adaptive_smearing}. Given a positive function $\rho$ on $\bbRd$, define
		\begin{equation}
			\label{eq:adaptive_smearing_measure}
			\bar{\rho}:u\in\bbRd\longmapsto \int\dy\rho(y)\vert\chi_u(y)\vert^2.
		\end{equation}
		Define also $\tilde{D}$ as in \eqref{eq:truncated_direct_term} with $\delta$ replaced by $\lambda$ in the definition of the set \eqref{eq:truncated_direct_term_set}. Then,
		\begin{equation}
			\label{eq:smearing_out_charges_difference}
			\vert \tilde{D}(\rho) - \tilde{D}(\bar{\rho})\vert \lesssim \int\rho^2,
		\end{equation}
		where the implicit constant depends only on $d$ and $\eta$.
	\end{lemma}
	
	The proof is postponed to Subsection~\ref{subsec:smearing_out_charges_proof}.
	
	\subsection{Thomas--Fermi approximation of the kinetic energy}
	
	\label{subsec:tf_approximation}
	
	The following proposition provides a rigorous implementation of the Thomas--Fermi approximation of the kinetic energy. To state it throughout its range of validity, we introduce the Thomas--Fermi constant
	\begin{equation*}
		c_{d,s}^\TF = \dfrac{(4\pi)^s}{1 + \frac{2s}{d}}\Gamma(\tfrac{d}{2} + 1)^{\frac{2s}{d}},
	\end{equation*}
	which coincides with \eqref{eq:thomas_fermi_constant} when $s = d/2$.
		
	\begin{proposition}[Thomas--Fermi approximation]
		\label{prop:tf_approximation_adaptive}
		Let $d \geq 1, s > 0$ and $\varepsilon > 0$. Let $\lambda$ be a positive $1$-Lipschitz function on $\bbRd$. Given an $L^2$-normalised function $\Psi \in H_\asym^s(\bbR^{dM})$, denote by $\rho$ and $\gamma$ its density and reduced density matrix, respectively. Let $\{\chi_u\}_u$ be as in Proposition~\ref{prop:adaptive_smearing} for some sufficiently small $\eta$. Define $\bar{\rho}$ as in \eqref{eq:adaptive_smearing_measure}. Then,
		\begin{equation*}
			c_{d,s}^\TF\int\bar{\rho}^{1 + \frac{2s}{d}} - (1 + \varepsilon)\Tr((-\Delta)^s\gamma) \lesssim \int\dfrac{\rho(y)}{\lambda(y)^{2s}}.
		\end{equation*}
		Here, the implicit constant depends only on $d,s$ and $\varepsilon$.
	\end{proposition}
	
	When $\lambda$ is a constant function, the family $\{\chi_u\}_u$ may be chosen as translates of a single fixed function $g$. Then, the smeared density takes the form $\bar{\rho} = \rho\ast\vert g\vert^2$. In this case, Proposition~\ref{prop:tf_approximation_adaptive} yields an estimate of the type proved in \cite[Lemma B.3]{LiebYau87} and \cite[Equations (5.14)-(5.22)]{Lieb81} for $s = 1$ and $d = 3$, and in \cite[Lemma 5]{FrankHofLapSol24} for $d \geq 1$ and $0 < s \leq 1$.
	
	In general, the family $\{\chi_u\}_u$ cannot be chosen as translates of a single fixed function, which means that we are strictly speaking not working with coherent states. Nonetheless, the proof of Proposition~\ref{prop:tf_approximation_adaptive} is very similar to that of \cite{FrankHofLapSol24,Lieb81,LiebYau87}. The only additional component is contained in the following lemma.
	
	\begin{lemma}[Fractional Leibniz rule]
		\label{lemma:adaptive_smearing_leibniz_rule}
		Make the same assumptions as in Proposition~\ref{prop:adaptive_smearing}. Then, for any $\varphi\in H^s(\bbRd)$ and $\varepsilon > 0$,
		\begin{equation}
			\label{eq:adaptive_smearing_leibniz_rule}
			\int_\bbRd\du\Vert \chi_u\varphi\Vert_{\dot{H}^s}^2 - (1 + \varepsilon)\Vert \varphi\Vert_{\dot{H}^s}^2 \lesssim \int_\bbRd\dy\dfrac{\vert \varphi(y)\vert^2}{\lambda(y)^{2s}}.
		\end{equation}
		Here, the implicit constant depends only on $d, s, \varepsilon$ and $\eta$.
	\end{lemma}
	
	The proof is given in Appendix~\ref{app:factional_leibniz_rule}.
	
	\begin{proof}[Proof of Proposition~\ref{prop:tf_approximation_adaptive}]
		Let $\varphi\in H^s(\bbRd)$ and set
		\begin{equation*}
			\tilde{\varphi}(\xi,u) = \int_{\bbRd}\dy e^{-\ui\xi\cdot y}\overline{\chi_u(y)}\varphi(y).
		\end{equation*}
		Then, an application of the Plancherel theorem and of Lemma~\ref{lemma:adaptive_smearing_leibniz_rule} gives		
		\begin{equation*}
			\iint_{\bbR^{2d}}\dfrac{\d{}\xi\du}{(2\pi)^d}\vert\xi\vert^{2s}\vert\tilde{\varphi}(\xi,u)\vert^2 - (1 + \varepsilon)\Vert \varphi\Vert_{\dot{H}^s}^2 \lesssim \int_\bbRd\dy\dfrac{\vert\varphi(y)\vert^2}{\lambda(y)^{2s}}.
		\end{equation*}
		The rest of the proof is essentially the same as in \cite[Lemma B.3]{LiebYau87}.
	\end{proof}
	
	\subsection{The Lieb--Thirring inequality}
	
	An important ingredient in our proof of Theorem~\ref{th:main_theorem} is the famous Lieb--Thirring inequality, which we recall here for completeness. For $s = 1$, this is due to Lieb and Thirring \cite{LiebThi76,LiebThi05}, and their original proof readily generalises to the full range $s > 0$; see also \cite[Chapter 4]{LiebSei10}, \cite[Theorem 4.60]{FrankLapWei22} and \cite{Frank21}. We refer to \cite{ReadSch26} and references therein for the currently best-known values of the optimal constant.
	
	\begin{lemma}
		Let $d \geq 1$ and $s > 0$. Given an $L^2$-normalised wavefunction $\Psi\in H_\asym^s(\bbR^{dM})$, denote by $\rho$ and $\gamma$ its density and reduced density matrix, respectively. Then,
		\begin{equation}
			\label{eq:lieb_thirring}
			\int\rho^{1 + \frac{2s}{d}} \lesssim \Tr((-\Delta)^s\gamma).
		\end{equation}
		By duality, this is equivalent to the inequality, for all $V\in L^1_\loc(\bbRd)$ with $V_-\in L^{1 + \frac{d}{2s}}(\bbRd)$,
		\begin{equation}
			\label{eq:lieb_thirring_duality}
			\Tr((-\Delta)^s + V)_- \lesssim \int V_-^{1 + \frac{d}{2s}}.
		\end{equation}
		Here, $V_- = \max(-V,0)$ denotes the negative part of $V$.
	\end{lemma}
	
	\subsection{Gathering the previous estimates}
	
	\begin{corollary}
		\label{cor:summary_so_far}
		Let $d \geq 1$, $\bfRL = (R_1,\dots,R_L) \in \bbR^{dL}$ and $Z > 0$. Given an $L^2$-normalised function $\Psi \in H_\asym^{d/2}(\bbR^{dM})$, denote by $\rho$ and $\gamma$ its density and reduced density matrix, respectively. Then, for any $0 < \varepsilon < 1$,
		\begin{multline}
		\label{eq:summary_so_far}
			\sum_{k = 1}^L\int\dfrac{\rho(y)Z}{\vert y - R_k\vert^d} - \sum_{1 \leq k<\ell\leq L}\dfrac{Z^2}{\vert R_k - R_\ell\vert^d} \leq (1 + \varepsilon)\dfrac{\vert \bbSd\vert}{2dc_d^\TF}(\ln M + C_\varepsilon)\Tr((-\Delta)^{d/2}\gamma)\\
			+ C_\varepsilon(Z + \ln M)\int\dfrac{\rho(y)}{\delta(y)^d}.
		\end{multline}
		Here, the constant $C_\varepsilon$ depends only on $d$ and $\epsilon$.
	\end{corollary}
	
	\begin{proof}[Proof of Corollary~\ref{cor:summary_so_far}]
		We start by applying Proposition~\ref{prop:electrostatic_inequality} to $\rho$. Bounding the last term of \eqref{eq:electrostatic_inequality} using the Lieb--Thirring inequality \eqref{eq:lieb_thirring}, we see that the right-hand side is already of the right form, so we need to deal only with $\tilde{D}(\rho)$. To this end, we use the family of functions $\{\chi_u\}_u$ from Proposition~\ref{prop:adaptive_smearing} with $\lambda = \delta $. Thus, we may apply Lemma~\ref{lemma:smearing_out_charges} to deduce
		\begin{equation*}
			\tilde{D}(\rho) \leq \tilde{D}(\bar{\rho}) + C_\varepsilon\int\rho^2,
		\end{equation*}
		where the smeared density $\bar{\rho}$ is defined as in Lemma~\ref{lemma:smearing_out_charges}. Again, after an application of the Lieb--Thirring inequality \eqref{eq:lieb_thirring}, the last term is of the desired form, so we focus on $\tilde{D}(\bar{\rho})$.
	
		Introduce $\Omega_M$ as in \eqref{eq:truncated_direct_term_set_far}, and split $\Omega \subset (\Omega \setminus \Omega_M)\cup\Omega_M$. On the one hand, the $\Omega\setminus\Omega_M$ part satisfies \eqref{eq:truncated_direct_term_close_bound} with $\bar{\rho}$ in place of $\rho$. In combination with Proposition~\ref{prop:tf_approximation_adaptive}, this implies, for any $0 < \varepsilon < 1$,
		\begin{equation*}
			\dfrac{1}{2}\iint_{\Omega\setminus\Omega_M}\dfrac{\bar{\rho}(y)\bar{\rho}(z)}{\vert y - z\vert^d} \leq (1 + \varepsilon)\dfrac{\vert\bbSd\vert}{2dc_d^\TF}(\ln M)\Tr((-\Delta)^{d/2}\gamma) + C_\varepsilon(\ln M)\int\dfrac{\rho(y)}{\delta(y)^d}.
		\end{equation*}
		On the other hand, as a consequence of \eqref{eq:adaptive_smearing_normalisation} and \eqref{eq:adaptive_smearing_contraction}, we have
		\begin{equation*}
			\int\bar{\rho} = M \quad \textmd{and} \quad \int\dfrac{\bar{\rho}(y)}{\delta(y)^d} \lesssim \int\dfrac{\rho(y)}{\delta(y)^d},
		\end{equation*}
		whence
		\begin{equation*}
			\dfrac{1}{2}\iint_{\Omega_M}\dfrac{\d{\bar{\rho}}(y)\d{\bar{\rho}}(z)}{\vert y - z\vert^d} \lesssim \int\dfrac{\d{\bar{\rho}}(y)}{\delta(y)^d} \lesssim \int\dfrac{\d{\rho(y)}}{\delta(y)^d}.
		\end{equation*}
		This completes the proof of Corollary~\ref{cor:summary_so_far}.
	\end{proof}
	
	\subsection{Domination of nearest neighbour interactions}
	
	Given $\bfxN = (x_1,\dots,x_N)$ and $1 \leq i \leq N$, set
	\begin{equation*}
		\tau_i = \min\{\vert x_i - x_j\vert: j = 1,\dots,N, j\neq i\}.
	\end{equation*}
	
	\begin{proposition}[Domination of nearest neighbour interactions]
		\label{prop:domination_nearest_neighbour_attraction}
		Let $d \geq 1$ and $0 < s < \frac{d + 2}{2}$. Given an $L^2$-normalised function $\Psi \in H_\asym^s(\bbR^{dN})$, denote by $\gamma$ its reduced density matrix. Then,
		\begin{equation}
			\label{eq:domination_nearest_neighbour_attraction}
			\langle\Psi,\sum_{i = 1}^N\tau_i^{-2s}\Psi\rangle \lesssim \Tr((-\Delta)^s\gamma).
		\end{equation}
	\end{proposition}
	
	The proofs of Proposition~\ref{prop:domination_nearest_neighbour_attraction} and Corollary~\ref{cor:domination_interaction_nearest_nuclei_sparse} below occupy the entirety of Section~\ref{sec:domination_nearest_neighbour_interactions}.
	
	This bound appears in \cite[Theorem 5]{LiebYau88} for $d = 3$ and $s\in\{\frac{1}{2},1\}$, but their proof easily generalises to the range $0 < s < \frac{d}{2}$ with $s \leq 1$. Moreover, it was proved in \cite[Equation (15)]{DuongNam25} that the same proof works without the constraint $s \leq 1$ using additionally the fractional IMS localisation formula \cite[Theorem 3.2]{LundholmNamPor16}. However, the proof breaks down for $s \geq \frac{d}{2}$ because it crucially relies on the Hardy inequality \eqref{eq:hardy}. Therefore, some nontrivial adaptation is needed for $\frac{d}{2} \leq s < \frac{d + 2}{2}$.
	
	Furthermore, a different proof was given in \cite[Corollary 2]{FeffermaLla86} for $d = 3$ and $s = 1/2$, which easily generalises to the range $0 < s < 1$ in any dimension $d \geq 1$. Although this proof does not extend to $s \geq 1$, it suggested that Proposition~\ref{prop:domination_nearest_neighbour_attraction} might be true for the full range $0 < s < \frac{d + 2}{2}$. Lastly, the particular case $d = 2$ and $s = 1$ was covered very recently in \cite[Proposition 4.3]{Schulz2026}.
		
	The error terms arising from Corollary~\ref{cor:summary_so_far} will not exactly be of the same form as in Proposition~\ref{prop:domination_nearest_neighbour_attraction}. More precisely, they will involve the interaction between electrons and their nearest nuclei. Because of the sparsity of the nuclei compared to the electrons, this allows us to prove a stronger estimate than Proposition~\ref{prop:domination_nearest_neighbour_attraction}.
	
	\begin{corollary}
		\label{cor:domination_interaction_nearest_nuclei_sparse}
		Let $d,L,M \geq 1$ and set  $N = L + M$. Given an $L^2$-normalised function $\Psi \in H_\asym^{d/2}(\bbR^{dN})$, denote by $\gamma$ its reduced density matrix. Then,
		\begin{equation*}
			\sum_{i =1 }^M\int_{\bbR^{dL}}\d{\bfRL}\int_{\bbR^{dM}}\d{\bfyM}\dfrac{\vert\Psi(\bfyM,\bfRL)\vert^2}{\delta(y_i)^d} \lesssim \dfrac{L}{N}\Big(1 + \ln\dfrac{N}{L}\Big)\Tr((-\Delta)^{d/2}\gamma).
		\end{equation*}
	\end{corollary}
	
	The proof of Corollary~\ref{cor:domination_interaction_nearest_nuclei_sparse} is given in Subsection~\ref{subsec:domination_nearest_nuclei_sparse}.
	
	\subsection{Proof of the lower bound in Theorem~\ref{th:main_theorem}}
	
	\label{subsec:proof_lower_bound_main_theorem}
	
	Fix $\Psi\in H_\asym^{d/2}(\bbRdN)$. We utilise the Lévy-Leblond method \cite{Levy‐Leb69} as in \cite{LiebYau87,LiebYau88}. Given $N \geq 3$, let $M$ be an integer between $1$ and $N - 2$, and $Z > 0$ a real number, both to be determined later. Set $L = N - M$. We split the $N$ variables into two groups of $M$ and $L$ particles, respectively. Then, by symmetry,
	\begin{multline}
		\label{eq:riesz_potential_levy_leblond}
		\int_{\bbRdN}\d{\bfxN}\sum_{1 \leq i<j\leq N}\dfrac{\vert\Psi(\bfxN)\vert^2}{\vert x_i - x_j\vert^d} = \dfrac{N(N - 1)}{2ZLM - Z^2L(L - 1)}\\
		\times\int_{\bbR^{dL}}\d{\bfRL}\int_{\bbR^{dM}}\d{\bfyM}\Big(\sum_{i = 1}^M\sum_{k = 1}^L\dfrac{Z}{\vert y_i - R_k\vert^d} - \sum_{1 \leq k<\ell \leq L}\dfrac{Z^2}{\vert R_k - R_\ell\vert^d}\Big)\vert\Psi(\bfyM,\bfRL)\vert^2.
	\end{multline}
	Hence, we may apply Corollary~\ref{cor:summary_so_far} to deduce, for almost every $\bfRL\in\bbR^{dL}$ and for all $0 < \varepsilon < 1$,
	\begin{multline}
		\label{eq:electrostatic_inequality_integrated}
		\int_{\bbR^{dM}}\d{\bfyM}\Big(\sum_{i = 1}^M\sum_{k = 1}^L\dfrac{Z}{\vert y_i - R_k\vert^d} - \sum_{1 \leq k<\ell \leq L}\dfrac{Z^2}{\vert R_k - R_\ell\vert^d}\Big)\vert\Psi(\bfyM,\bfRL)\vert^2\\
		\leq (1 + \varepsilon)\dfrac{\vert \bbSd\vert}{2dc_d^\TF}(\ln M + C_\varepsilon)\Tr((-\Delta)^{d/2}\gamma_\bfRL) + C_\varepsilon(Z + \ln M)\int_\bbRd\dfrac{\rho_\bfRL(y)}{\delta(y)^d},
	\end{multline}
	where $\rho_\bfRL$ and $\gamma_\bfRL$ denote the density and reduced density matrix of $\Psi(\cdot,\bfRL)$, respectively.
	
	Next, we integrate \eqref{eq:electrostatic_inequality_integrated} over $\bfRL\in\bbR^{dL}$, and observe that
	\begin{equation*}
		\int_{\bbR^{dL}}\d{\bfRL}\Tr((-\Delta)^{d/2}\gamma_\bfRL) = \dfrac{M}{N}\Tr((-\Delta)^{d/2}\gamma),
	\end{equation*}
	where $\gamma$ denotes the reduced density matrix of $\Psi$, and
	\begin{equation*}
		\int_{\bbR^{dL}}\d{\bfRL}\int_\bbRd\dfrac{\rho_\bfRL(y)}{\delta(y)^d} = \sum_{i = 1}^M\int_{\bbR^{dL}}\d{\bfRL}\int_{\bbR^{dM}}\d{\bfyM}\dfrac{\vert\Psi(\bfyM,\bfRL)\vert^2}{\delta(y_i)^d}.
	\end{equation*}
	Bounding the second term using Corollary~\ref{cor:domination_interaction_nearest_nuclei_sparse}, we find, for any $0 < \varepsilon < 1$,
	\begin{multline*}
		\int_{\bbR^{dL}}\d{\bfRL}\int_{\bbR^{dM}}\d{\bfyM}\Big(\sum_{i = 1}^M\sum_{k = 1}^L\dfrac{Z}{\vert y_i - R_k\vert^d} - \sum_{1 \leq k<\ell \leq L}\dfrac{Z^2}{\vert R_k - R_\ell\vert^d}\Big)\vert\Psi(\bfyM,\bfRL)\vert^2\\
		\leq (1 + \varepsilon)\dfrac{\vert \bbSd\vert}{2dc_d^\TF}\Big(\ln M + C_\varepsilon + C_\varepsilon(Z + \ln M)\dfrac{L}{N}\ln\Big(\dfrac{N}{L}\Big)\Big)\Tr((-\Delta)^{d/2}\gamma).
	\end{multline*}
	Finally, we insert the previous bound into \eqref{eq:riesz_potential_levy_leblond} and choose
	\begin{equation*}
		Z = \dfrac{M}{L}, \quad L = \Big\lfloor\dfrac{N}{\sqrt{\ln N}}\Big\rfloor \quad \textmd{and} \quad M = N - L.
	\end{equation*}
	This choice of parameters is such that the prefactor in \eqref{eq:riesz_potential_levy_leblond} tends to one, and $\ln M \sim \ln N$. Thus, taking $N \rightarrow +\ii$ followed by $\varepsilon \rightarrow 0$ concludes the proof of the lower bound in Theorem~\ref{th:main_theorem}.

	\section{Proof of Propositions~\ref{prop:electrostatic_inequality}~and~\ref{prop:adaptive_smearing}, and Lemma~\ref{lemma:smearing_out_charges}}

	\label{sec:electrostatic_and_thomas_fermi}

	\subsection{Proof of Proposition~\ref{prop:electrostatic_inequality}}

	\label{subsec:proof_electrostatic_inequality}

	Denote by $X$ the set $(0,\infty)\times\bbRd$, and equip it with the measure
	\begin{equation*}
		\d{\varpi}(r,a) = \dfrac{d}{\vert\bbBd\vert}\dfrac{\dr\d{a}}{r^{2d + 1}},
	\end{equation*}
	where $\vert\bbBd\vert = \pi^{d/2}/\Gamma(\frac{d}{2} + 1)$ denotes the volume of the unit ball. Then, the Fefferman--de la Llave decomposition \cite{FeffermaLla86} reads, for all $y,z\in\bbRd$,
	\begin{equation}
		\label{eq:fefferman_de_la_llave_decomposition}
		\dfrac{1}{\vert y - z\vert^d} = \int_X\d{\varpi}(r,a)\1_{B_r(a)}(y)\1_{B_r(a)}(z);
	\end{equation}
	see \cite{HainzlSei02} for a generalisation of this decomposition.
	
	Given $(r,a)\in X$, set
	\begin{equation*}
		m_r(a) = \int_{B_r(a)}\rho(y) \quad \textmd{and} \quad L_r(a) = \sum_{k = 1}^L\1_{B_r(a)}(R_k).
	\end{equation*}
	Thus, the Fefferman--de la Llave decomposition \eqref{eq:fefferman_de_la_llave_decomposition} yields
	\begin{equation*}
		\sum_{k = 1}^L\int\dfrac{\rho(y)Z}{\vert y - R_k\vert^d} = \int_X\d\varpi(r,a)Zm_r(a)L_r(a).
	\end{equation*}
	and
	\begin{equation*}
		\sum_{1 \leq k<\ell \leq L}\dfrac{Z^2}{\vert R_k - R_\ell\vert^d} = \dfrac{1}{2}\int_X\d{\varpi}(r,a)Z^2L_r(a)(L_r(a) - 1).
	\end{equation*}
	Our next step is to use that, for any $m \geq 0$ and any integer $L \geq 0$,
	\begin{equation*}
		ZmL - \dfrac{1}{2}Z^2L(L - 1) \leq \Big(\dfrac{1}{2}m^2 + Zm\Big)\1(L \geq 1).
	\end{equation*}
	This is clearly true for $L = 0$, and, when $L \geq 1$, it follows by rewriting the left-hand side as
	\begin{equation*}
		-\dfrac{1}{2}(m - Z\sqrt{L(L - 1)})^2 + \dfrac{1}{2}m^2 + mZ(L - \sqrt{L(L - 1)}),
	\end{equation*}
	and bounding $L - \sqrt{L(L - 1)} \leq 1$.
	
	In summary, we have shown that
	\begin{multline*}
		\sum_{k = 1}^L\int\dfrac{\rho(y)Z}{\vert y - R_k\vert^d} - \sum_{1 \leq k<\ell \leq L}\dfrac{Z^2}{\vert R_k - R_\ell\vert^d} \leq \dfrac{1}{2}\int_X\d{\varpi}(r,a)m_r(a)^2\1(L_r(a) \geq 1)\\
		+ \int_X\d{\varpi}(r,a)Zm_r(a)\1(L_r(a) \geq 1).
	\end{multline*}
	Next, we claim that
	\begin{equation}
		\label{eq:electrostatic_inequality_claim_1}
		\dfrac{1}{2}\int_X\d{\varpi}(r,a)m_r(a)^2\1(L_r(a) \geq 1) - \tilde{D}(\rho) \lesssim \int\rho^2
	\end{equation}
	and
	\begin{equation}
		\label{eq:electrostatic_inequality_claim_2}
		\int_X\d{\varpi}(r,a)Zm_r(a)\1(L_r(a) \geq 1) \lesssim \int\dfrac{\rho(y)Z}{\delta(y)^d}.
	\end{equation}
	Together, these bounds imply \eqref{eq:electrostatic_inequality}. Therefore, what remains is to establish \eqref{eq:electrostatic_inequality_claim_1} and \eqref{eq:electrostatic_inequality_claim_2}.
	
	Regarding \eqref{eq:electrostatic_inequality_claim_2}, we simply use that $y\in B_r(a)$ and $L_r(a) \geq 1$ implies $\delta(y) \leq 2r$. In fact, that $L_r(a) \geq 1$ means that there exists $R_k\in B_r(a)$, which implies $r \geq \vert y - R_k\vert/2$.
	
	Now, we turn to \eqref{eq:electrostatic_inequality_claim_1}. The previous argument gives
	\begin{multline*}
		\dfrac{1}{2}\int_X\d{\varpi}(r,a)m_r(a)^2\1(L_r(a) \geq 1)\\
		\leq \dfrac{1}{2}\int_X\d{\varpi}(r,a)\iint_{B_r(a)\times B_r(a)}\rho(y)\rho(z)\1(r \geq \max(\delta(y),\delta(z))/2).
	\end{multline*}
	To bound the right-hand side, we split the last double integral between its restriction to $\Omega$ and its complement $\Omega^\complement$, where we recall that $\Omega$ was defined in \eqref{eq:truncated_direct_term_set}. By dropping the condition $r \geq \max(\delta(x),\delta(y))/2$ and using the Fefferman--de la Llave decomposition \eqref{eq:fefferman_de_la_llave_decomposition}, it is easy to see that the term restricted to $\Omega$ is bounded by $\tilde{D}(\rho)$. In contrast, the restriction to $\Omega^\complement$ is bounded by
	\begin{equation*}
		\iint_{\Omega^\complement}\dfrac{\rho(y)\rho(z)}{\max(\delta(y),\delta(z))^d} \lesssim \int\rho^2,
	\end{equation*}
	up to a multiplicative constant. Here, we used that, by $1$-Lipschitz continuity of $\delta$, it obeys, for any $(y,z)\in\Omega^\complement$,
	\begin{equation*}
		\delta(z)/2 \leq \delta(y) \leq 2\delta(z).
	\end{equation*}
	This proves \eqref{eq:electrostatic_inequality_claim_1}, and thereby concludes the proof of Proposition~\ref{prop:electrostatic_inequality}.
	
	\subsection{Proof of Proposition~\ref{prop:adaptive_smearing}}
	
	\label{subsec:local_averaging_construction}
	
	First, we construct the family $\{\chi_u\}_u$. Fix an $L^2$-normalised smooth function $h$ on $\bbRd$ with compact support in the unit ball. Set
	\begin{equation*}
		h_u(y) = (\eta\lambda(u))^{-d/2}h\Big(\dfrac{u - y}{\eta\lambda(u)}\Big) \quad \textmd{and} \quad H(y) = \int_\bbRd\du\vert h_u(y)\vert^2,
	\end{equation*}
	and define
	\begin{equation*}
		\chi_u(y) = \dfrac{h_u(y)}{\sqrt{H(y)}}.
	\end{equation*}
	
	Next, we show that $\{\chi_u\}_u$ satisfies the properties given in Proposition~\ref{prop:adaptive_smearing}. The first claims in \eqref{eq:adaptive_smearing_normalisation} and \eqref{eq:adaptive_smearing_support_and_regularity} are both immediate. Moreover, the second estimate in \eqref{eq:adaptive_smearing_support_and_regularity} follows from \eqref{eq:adaptive_smearing_contraction} and some elementary computation. Finally, we claim that $H$ obeys
	\begin{equation}
		\label{eq:adaptive_smearing_proof_normalisation}
		\vert H(y) - 1\vert \lesssim \eta,
	\end{equation}
	which, after a $y$-integration, gives the second bound in \eqref{eq:adaptive_smearing_normalisation}. Hence, all that remains in order to prove Proposition~\ref{prop:adaptive_smearing} is to establish \eqref{eq:adaptive_smearing_proof_normalisation}. We only provide an upper bound and leave the lower bound as an exercise to the reader.
	
	A change of variables together with an application of the triangle inequality yields
	\begin{multline*}
		H(y) \leq (1 + \eta)\int_\bbRd\du(\eta\lambda(y + u))^{-d}\Big\vert h\Big(\dfrac{u}{\eta\lambda(y)}\Big)\Big\vert^2\\
		+ \Big(1 + \dfrac{1}{\eta}\Big)\int_\bbRd\du(\eta\lambda(y + u))^{-d}\Big\vert h\Big(\dfrac{u}{\eta\lambda(y + u)}\Big) - h\Big(\dfrac{u}{\eta\lambda(y)}\Big)\Big\vert^2.
	\end{multline*}
	Thanks to \eqref{eq:adaptive_smearing_contraction}, the first integral is easily seen to be bounded by $1 + C\eta$,	whereas the second one can be restricted to the set
	\begin{equation*}
		\Big\{u\in\bbRd: \vert u\vert \leq \dfrac{\eta}{1 - \eta}\lambda(y)\Big\}
	\end{equation*}
	without changing its value. In addition, as a consequence of the mean-value theorem, the integrand obeys
	\begin{equation*}
		\Big\vert h\Big(\dfrac{u}{\eta\lambda(y + u)}\Big) - h\Big(\dfrac{u}{\eta\lambda(y)}\Big)\Big\vert \lesssim \dfrac{\vert u\vert}{\lambda(y)},
	\end{equation*}
	which implies that the integral is bounded by $C\eta$. This shows \eqref{eq:adaptive_smearing_proof_normalisation}, which concludes the proof of Proposition~\ref{prop:adaptive_smearing}.
	
	\subsection{Proof of Lemma~\ref{lemma:smearing_out_charges}}
	
	\label{subsec:smearing_out_charges_proof}
	
	Define the kernel
	\begin{equation*}
		K(y,z) = \dfrac{\1(\vert y - z\vert \geq \max(\lambda(y),\lambda(z))/2)}{\vert y - z\vert^d}.
	\end{equation*}
	Thus, we may use \eqref{eq:adaptive_smearing_normalisation} to rewrite $\tilde{D}(\rho)$ and $\tilde{D}(\bar{\rho})$ as
	\begin{equation*}
		\tilde{D}(\rho) = \dfrac{1}{2}\iiiint\rho(y)\rho(z)\vert \chi_u(y)\vert^2\vert \chi_v(z)\vert^2K(y,z)
	\end{equation*}
	and
	\begin{equation*}
		\tilde{D}(\bar{\rho}) = \dfrac{1}{2}\iiiint\rho(y)\rho(z)\vert \chi_u(y)\vert^2\vert \chi_v(z)\vert^2K(u,v).
	\end{equation*}
	
	We estimate the difference between the two kernels on the support of $\chi_u(y)\chi_v(z)$. Fix $y,z,u,v$ in that support. We claim that
	\begin{equation}
		\label{eq:smearing_out_charges_kernel_difference}
		\vert K(y,z) - K(u,v)\vert \lesssim P_{\max(\lambda(y),\lambda(z))}(y - z),
	\end{equation}
	where
	\begin{equation*}
		P_t(x) = \dfrac{t}{(t^2 + \Vert x\Vert^2)^{\frac{d + 1}{2}}}
	\end{equation*}
	denotes the Poisson kernel up to a normalisation factor (see e.g. \cite[Chapter 1.1]{SteinWei71}). The support condition gives $\vert y - u\vert \leq \eta\lambda(u)$. As a result of \eqref{eq:adaptive_smearing_contraction}, this implies
	\begin{equation}
		\label{eq:smearing_out_charges_distance_estimates}
		\dfrac{\lambda(y)}{1 + \eta} \leq \lambda(u) \leq \dfrac{\lambda(y)}{1 - \eta} \quad \textmd{and} \quad \vert y - u\vert \leq \dfrac{\eta}{1 - \eta}\lambda(y).
	\end{equation}
	Likewise for $z$ and $v$. Next, we choose $A > 0$ large enough (depending only on $\eta$). When $\vert y - z\vert \leq A\max(\lambda(y),\lambda(z))$, the cutoff defining the kernel $K$ yields
	\begin{equation}
		\label{eq:smearing_out_charges_kernel_difference_case_1}
		K(y,z) \lesssim \max(\lambda(y),\lambda(z))^{-d} \quad \textmd{and} \quad K(u,v) \lesssim \max(\lambda(y),\lambda(z))^{-d},
	\end{equation}
	as a result of \eqref{eq:smearing_out_charges_distance_estimates}. In contrast, when $\vert y - z\vert > A\max(\lambda(y),\lambda(z))$, a sufficiently large choice of $A$ and the estimate \eqref{eq:smearing_out_charges_distance_estimates} ensure that
	\begin{equation*}
		\vert u - v\vert \geq \vert y - z\vert/2 \quad \textmd{and} \quad \vert u - v\vert \geq \max(\lambda(y),\lambda(z)).
	\end{equation*}
	Thus, the indicator functions in the two kernels are equal to one, and the mean-value theorem gives
	\begin{equation}
		\label{eq:smearing_out_charges_kernel_difference_case_2}
		\vert K(y,z) - K(u,v)\vert \lesssim \dfrac{\vert y - u\vert  + \vert z - v\vert}{\vert y - z\vert^{d + 1}} \lesssim \dfrac{\max(\lambda(y),\lambda(z))}{\vert y - z\vert^{d + 1}},
	\end{equation}
	under the condition $\vert y - z\vert > A\max(\lambda(y),\lambda(z))$. Combining \eqref{eq:smearing_out_charges_kernel_difference_case_1} and \eqref{eq:smearing_out_charges_kernel_difference_case_2} yields \eqref{eq:smearing_out_charges_kernel_difference}.
	
	Next, we apply \eqref{eq:smearing_out_charges_kernel_difference}, integrate out $u$ and $v$, and split $\lambda(y) \geq \lambda(z)$ and $\lambda(y) < \lambda(z)$ to find
	\begin{equation*}
		\vert \tilde{D}(\rho) - \tilde{D}(\bar{\rho})\vert \lesssim \int_\bbRd\dy\rho(y)(P_{\lambda(y)}\ast\rho)(y).
	\end{equation*}
	After that, we introduce, for any $y \in \bbRd$, the Hardy--Littlewood maximal function
	\begin{equation*}
		M\rho(y) = \sup_{r > 0}\dfrac{1}{\vert B_r(0)\vert}\int_{B_r(y)}\dz\rho(z),
	\end{equation*}
	and use that, for any $t > 0$ and $y\in\bbRd$,
	\begin{equation*}
		P_t\ast\rho(y) \lesssim M\rho(y)
	\end{equation*}
	(see for example \cite[Theorem 3.10]{SteinWei71}), to deduce
	\begin{equation*}
		\vert \tilde{D}(\rho) - \tilde{D}(\bar{\rho})\vert \lesssim \int_\bbRd\dy\rho(y)(M\rho)(y).
	\end{equation*}
	Therefore, an application of the Hardy--Littlewood maximal inequality \cite[Theorem 3.7]{SteinWei71} concludes the proof of Lemma~\ref{lemma:smearing_out_charges}.
	
	\section{Domination of nearest neighbour interactions}
	
	\label{sec:domination_nearest_neighbour_interactions}
	
	The entirety of this section is devoted to the proofs of Proposition~\ref{prop:domination_nearest_neighbour_attraction} and Corollary~\ref{cor:domination_interaction_nearest_nuclei_sparse}. One of the main ingredients in the proof of Proposition \ref{prop:domination_nearest_neighbour_attraction} is the following lemma, which can be thought of as a quantitative characterisation of the exchange hole with respect to the local length scale dictated by the function $\lambda$.
	
	\begin{lemma}[Local exchange hole]
		\label{lemma:local_exchange_hole}
		Let $d \geq 1$ and $0 < s < \frac{d + 2}{2}$. Let $\lambda:\bbR^d \rightarrow\bbR^+$ be $1$-Lipschitz. Let $0 < \varepsilon < \eta < 1$. Denote by $B_y^{(\epsilon)}$ and $B_y^{(\eta)}$ the balls of centre $y$ and of radii $\varepsilon \lambda(y)$ and $\eta \lambda(y)$, respectively. Then, the inequality
		\begin{equation}
			\label{eq:hardy_fermionic}
			\dfrac{\1_{B_y^{(\varepsilon)}}(z)}{\vert y - z\vert^{2s}} \lesssim (-\Delta_z)_{\vert B_y^{(\eta)}}^s + \dfrac{\1_{B_y^{(\eta)}}(z)}{\lambda(y)^{2s}}
		\end{equation}
		holds in the quadratic form sense on $H^s_\asym(\bbR^{2d})$. Here, the implicit constant depends only on $d,s,\varepsilon$ and $\eta$.
	\end{lemma}
	
	The proof of Lemma~\ref{lemma:local_exchange_hole} is given in Subsection~\ref{subsec:local_exchange_hole}, and it relies on a combination of an IMS localisation formula and a Hardy inequality for antisymmetric wavefunctions; both arguments are stated and proved in Subsections~\ref{subsec:fractional_ims}~and~\ref{subsec:hardy_antisymmetric}, respectively.
	
	\subsection{Proof of Proposition \ref{prop:domination_nearest_neighbour_attraction}}
	
	\label{subsec:domination_nearest_neigbour_interaction}
	
	Define the $N$-body operator
	\begin{equation*}
		H_N = \sum_{i = 1}^N(-\Delta_i)^s - \sum_{i = 1}^N\dfrac{C_1}{\tau_i^{2s}},
	\end{equation*}
	for some $C_1 > 0$ to be chosen later. The claim follows from the positivity of this operator, which we prove using the Lévy-Leblond method \cite{Levy‐Leb69} in a similar way to \cite{LiebYau88}. Write $N = M + L$, for some parameters $M,L\geq 1$ to be chosen later. Given $\bfxN = (x_1,\dots,x_N)$, we denote the first $M$ variables by $\bfyM = (y_1,\dots,y_M)$ and the remaining $L$ variables by $\bfRL = (R_1,\dots,R_L)$. Recall the definitions \eqref{eq:distance_electron_nearest_nucleus} and \eqref{eq:voronoi_cell}. Set
	\begin{equation}
		\label{eq:distance_nucleus_nearest_nucleus}
		D_k = \min\{\vert R_k - R_\ell\vert : \ell = 1 ,\dots, L, \ell\neq k\}.
	\end{equation}
	Denote by $B_k$ and $\tilde{B}_k$ the balls of centre $R_k$ and radii $D_k/2$ and $D_k/4$, respectively; both balls lie in $\Gamma_k$.
	
	\begin{figure}[ht]
		\centering
		\resizebox{0.4\textwidth}{!}{%
			\def\biglen{20cm} 
\tikzset{
	half plane/.style={ to path={
			($(\tikztostart)!.5!(\tikztotarget)!#1!(\tikztotarget)!\biglen!90:(\tikztotarget)$)
			-- ($(\tikztostart)!.5!(\tikztotarget)!#1!(\tikztotarget)!\biglen!-90:(\tikztotarget)$)
			-- ([turn]0,2*\biglen) -- ([turn]0,2*\biglen) -- cycle}},
	half plane/.default={1pt}
}

\def\maxxy{4} 

\begin{tikzpicture}
	\def\nuclei{(0,0),(-2.7,2.1),(0.2,3.3),(3.1,1.7),(3.5,-3.1),(-0.9,-3.2),(-3.3,-0.5)};
	
	\begin{scope}
		\clip (-\maxxy,-\maxxy) rectangle (\maxxy,\maxxy);
		\fill[black] (0,0) circle (4*\biglen);
	\end{scope}
	
	\xintForpair #1#2 in \nuclei \do{
		\edef\nucleusa{#1,#2}
		\begin{scope}
			\xintForpair \#3#4 in \nuclei \do{
				\edef\nucleusb{#3,#4}
				\ifx\nucleusa\nucleusb\relax 
				\tikzstyle{myclip}=[];
				\else
				\tikzstyle{myclip}=[clip];
				\fi;
				\path[myclip] (#3,#4) to[half plane] (#1,#2);
			}
			\clip (-\maxxy,-\maxxy) rectangle (\maxxy,\maxxy); 
			
			\edef\nucleusnull{0,0}
			\ifx\nucleusa\nucleusnull\relax
			\fill[white] (#1,#2) circle (4*\biglen); 
			\def\dist{sqrt(0.2*0.2 + 3.3*3.3)};
			\filldraw[draw=Magenta,fill=Magenta!45,line width=2pt] (0,0) circle (\dist/2);
			\filldraw[draw=Red,fill=Red!45,line width=2pt] (0,0) circle (\dist/4);
			\fill[fill=Red] (0,0) circle (3pt); 
			\else
			\fill[fill=white] (#1,#2) circle (4*\biglen); 
			\fill[fill=black] (#1,#2) circle (3pt); 
			\fi;
		\end{scope}
	}
	
	\pgfresetboundingbox
	\draw[black] (-\maxxy,-\maxxy) rectangle (\maxxy,\maxxy);
\end{tikzpicture}
		}
		\caption{The Voronoi cell $\Gamma_k$ and the balls ${\color{Magenta}B_k}$ and ${\color{Red}\tilde{B}_k}$ associated with the nucleus ${\color{Red}R_k}$.}
		\label{fig:voronoi_cells_balls}
	\end{figure}
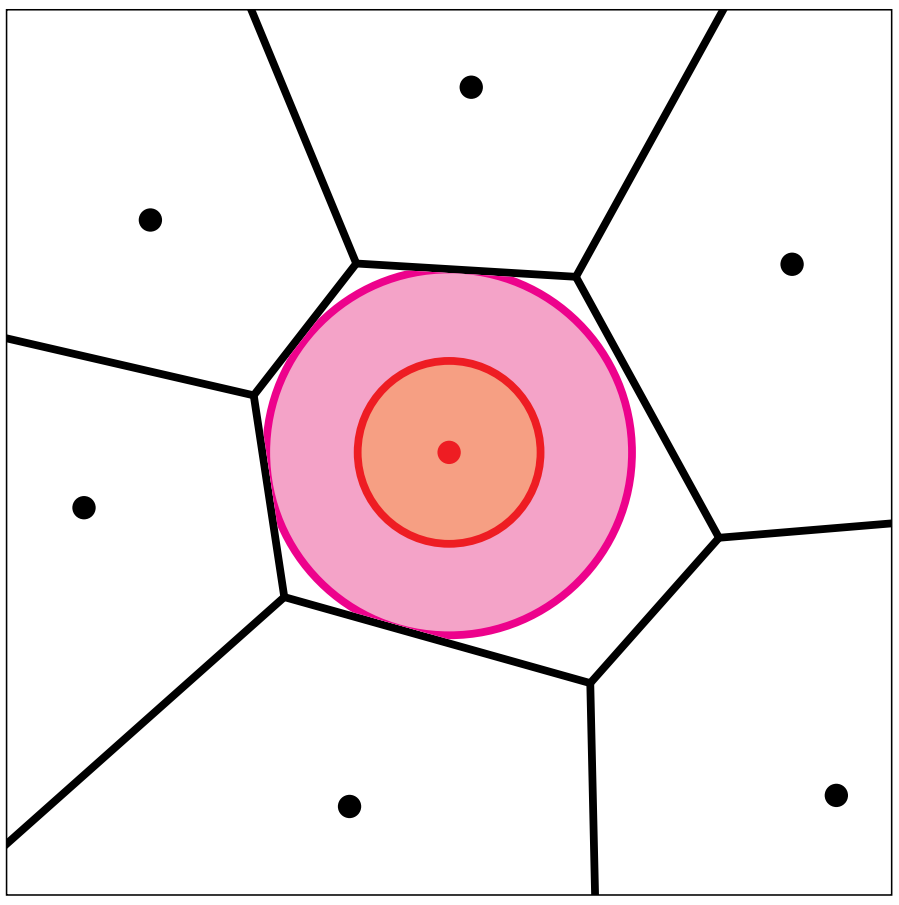
	
	Define
	\begin{equation*}
		\tilde{H}_{M,L} = \sum_{i = 1}^M(-\Delta_{y_i})^s  - \sum_{i = 1}^M\dfrac{\mu}{\delta(y_i)^{2s}} + \sum_{k = 1}^L\dfrac{\nu}{D_k^{2s}},
	\end{equation*}
	for some parameters $\mu,\nu > 0$. To ensure that the inequality
	\begin{equation}
		\label{eq:domination_nearest_neighbour_attraction_hamiltonian_lower_bound}
		\langle\Psi,H_N\Psi\rangle \geq \dfrac{N}{M}\langle\Psi,\tilde{H}_{M,L}\Psi\rangle
	\end{equation}
	holds for any $\Psi\in H_\asym^s(\bbRdN)$, we require
	\begin{equation}
		\label{eq:domination_nearest_neighbour_attraction_parameter_condition}
		C_1 \leq \dfrac{\mu L}{N - 1} - \dfrac{\nu L}{M}.
	\end{equation}

	Let us justify the assumption \eqref{eq:domination_nearest_neighbour_attraction_parameter_condition} briefly. First, it is clear that the kinetic terms on both sides of the inequality \eqref{eq:domination_nearest_neighbour_attraction_hamiltonian_lower_bound} are equal. Second, using that $\tau_i \leq D_k$, for any $M + 1\leq i \leq N$ with $k = M - i$, we get
	\begin{equation}
		\label{eq:domination_nearest_neighbour_interaction_bound_cross_term}
		\sum_{i = 1}^N\langle\Psi,\tau_i^{-2s}\Psi\rangle = \dfrac{N}{L}\sum_{i = M + 1}^N\langle\Psi,\tau_i^{-2s}\Psi\rangle \geq \dfrac{N}{L}\sum_{k = 1}^L\langle\Psi,D_k^{-2s}\Psi\rangle.
	\end{equation}
	Third, we claim that
	\begin{equation*}
		\sum_{i = 1}^N\langle\Psi,\tau_i^{-2s}\Psi\rangle \leq \dfrac{N(N - 1)}{ML}\sum_{i = 1}^M\langle\Psi,\delta(y_i)^{-2s}\Psi\rangle. 
	\end{equation*}
	To prove it, we introduce, for any $\bfxN = (x_1,\dots,x_N)$ and $\bfI \subset\{1,\dots,N\}$,
	\begin{equation*}
		\delta_\bfI(x_i) = \min\{\vert x_i - x_j\vert: j\in\bfI\}.
	\end{equation*}
	By symmetry,
	\begin{equation}
		\label{eq:domination_nearest_nuclei_identity}
		\sum_{i = 1}^M\int_{\bbR^{dL}}\d{\bfRL}\int_{\bbR^{dM}}\d{\bfyM}\dfrac{\vert\Psi(\bfRL,\bfyM)\vert^2}{\delta(y_i)^{2s}} = {N \choose L}^{-1}\sum_{i = 1}^N\sum_{\substack{\bfI\subset\{1,\dots,N\}\\ \vert\bfI\vert = L, i\notin\bfI}}\int_\bbRdN\d{\bfxN}\dfrac{\vert\Psi(\bfxN)\vert^2}{\delta_\bfI(x_i)^{2s}}.
	\end{equation}
	We get a lower bound by dropping all the sets $\bfI$ for which $\delta(x_i) \neq \tau_i$. Counting the number of remaining terms gives \eqref{eq:domination_nearest_neighbour_interaction_bound_cross_term}. This proves that \eqref{eq:domination_nearest_neighbour_attraction_hamiltonian_lower_bound} holds under the condition \eqref{eq:domination_nearest_neighbour_attraction_parameter_condition}.
	
	As a consequence of \eqref{eq:domination_nearest_neighbour_attraction_hamiltonian_lower_bound}, the positivity of $H_N$ follows from that of the operator $\tilde{H}_{M,L}$. In Lemma~\ref{lemma:domination_nearest_neighbour_nonnegativity} below, we prove that $\tilde{H}_{M,L}$ is positive under the conditions
	\begin{equation}
		\label{eq:domination_nearest_neighbour_attraction_parameter_condition_second}
		0 < \mu \lesssim 1 \quad \textmd{and} \quad \mu^{1 + \frac{d}{2s}} \lesssim \nu.
	\end{equation}
	It is easy to see that, by taking $M$ and $L$ of order $N$ and $C_1$ small enough, the conditions in \eqref{eq:domination_nearest_neighbour_attraction_parameter_condition} and \eqref{eq:domination_nearest_neighbour_attraction_parameter_condition_second} can all be fulfilled at once. This completes the proof of Proposition~\ref{prop:domination_nearest_neighbour_attraction}.
	
	\begin{lemma}
		\label{lemma:domination_nearest_neighbour_nonnegativity}
		Let $\mu$ and $\nu$ satisfy
		\begin{equation}
			\label{eq:domination_nearest_neighbour_positivity_condition}
			0 < \mu \lesssim 1 \quad \textmd{and} \quad \mu^{1 + \frac{d}{2s}} \lesssim \nu.
		\end{equation}
		Define the $(M + L)$-body operator
		\begin{equation*}
			\tilde{H}_{M,L} = \sum_{i = 1}^M(-\Delta_{y_i})^s - \sum_{i = 1}^M\dfrac{\mu}{\delta(y_i)^{2s}} + \sum_{k = 1}^K\dfrac{\nu}{D_k^{2s}}.
		\end{equation*}
		Then, $\tilde{H}_{M,L}$ is positive on $H_\asym^s(\bbR^{d(L + M)})$.
	\end{lemma}
	
	\begin{proof}[Proof of Lemma \ref{lemma:domination_nearest_neighbour_nonnegativity}]
		By definition of the Voronoi cells \eqref{eq:voronoi_cell}, we may expand
		\begin{equation*}
			\dfrac{1}{\delta(y_i)^{2s}} = \sum_{k = 1}^L\dfrac{\1_{\Gamma_k}(y_i)}{\vert y_i - R_k\vert^{2s}}.
		\end{equation*}
		Fix all coordinates except $y_i$ and $R_k$. Take $\lambda(y) = \min_{\ell\neq k}\vert y - R_\ell\vert$. Then, $\lambda(R_k) = D_k$, and the variables $y_i$ and $R_k$ form an antisymmetric pair. Therefore, we may apply Lemma~\ref{lemma:local_exchange_hole} to deduce
		\begin{equation*}
			\dfrac{\1_{\tilde{B}_k}(y_i)}{\vert y_i - R_k\vert^{2s}} \lesssim (-\Delta_{y_i})^s_{\vert B_k} + \dfrac{\1_{B_k}(y_i)}{D_k^{2s}}.
		\end{equation*}
		Moreover, by disjointness of the balls $B_k$,
		\begin{equation*}
			\sum_{k = 1}^L(-\Delta)_{\vert B_k}^s \leq (-\Delta)^s.
		\end{equation*}
		Hence, we have shown that
		\begin{equation}
			\label{eq:domination_nearest_neighbour_nonnegativity_bound_1}
			\sum_{i = 1}^M\dfrac{1}{\delta(y_i)^{2s}}\leq C_{d,s}\sum_{i = 1}^M(-\Delta_{y_i})^s + \sum_{i = 1}^MV(y_i),
		\end{equation}
		where $V$ is defined on each $\Gamma_k$ by
		\begin{equation}
			\label{eq:potential_voronoi_cell}
			V(y) = \dfrac{\1_{\tilde{B}_k^\complement}(y)}{\vert y - R_k\vert^{2s}} + C_{d,s}\dfrac{\1_{B_k}(y)}{D_k^{2s}}.
		\end{equation}
		Said differently, the original potential remains the same outside $\tilde{B}_k$, and the singularity inside $\tilde{B}_k$ was controlled by the kinetic energy on $B_k$ and a bounded error there. This is the use of the exchange hole announced at the end of Section~\ref{sec:introduction_main_result}.
		
		\begin{figure}[ht]
			\centering
			\begin{subfigure}{0.4\textwidth}
				\centering
				\resizebox{\textwidth}{!}{%
					\def\biglen{20cm} 
\tikzset{
	half plane/.style={ to path={
			($(\tikztostart)!.5!(\tikztotarget)!#1!(\tikztotarget)!\biglen!90:(\tikztotarget)$)
			-- ($(\tikztostart)!.5!(\tikztotarget)!#1!(\tikztotarget)!\biglen!-90:(\tikztotarget)$)
			-- ([turn]0,2*\biglen) -- ([turn]0,2*\biglen) -- cycle}},
	half plane/.default={1pt}
}

\def\maxxy{4} 

\begin{tikzpicture}
	\def\nuclei{(0,0),(-2.7,2.1),(0.2,3.3),(3.1,1.7),(3.5,-3.1),(-0.9,-3.2),(-3.3,-0.5)}
	
	\begin{scope}
		\clip (-\maxxy,-\maxxy) rectangle (\maxxy,\maxxy);
		\fill[black] (0,0) circle (4*\biglen);
	\end{scope}
	
	\xintForpair #1#2 in \nuclei \do{
		\edef\nucleusa{#1,#2}
		\begin{scope}
			\edef\dist{10}
			\xintForpair \#3#4 in \nuclei \do{
				\edef\nucleusb{#3,#4}
				\ifx\nucleusa\nucleusb 
				\tikzstyle{myclip}=[]
				\else
				\tikzstyle{myclip}=[clip]
				\pgfmathsetmacro{\dist}{min(\dist,veclen(#3-#1,#4-#2))}
				\fi
				\path[myclip] (#3,#4) to[half plane] (#1,#2);
			}
			\clip (-\maxxy,-\maxxy) rectangle (\maxxy,\maxxy); 
			
			\fill[Red!45] (#1,#2) circle (4*\biglen); 
			
			\filldraw[draw=Red,fill=white,line width=2pt] (#1,#2) circle (\dist/4);
			
			\fill[fill=Red] (#1,#2) circle (3pt); 

		\end{scope}
	}
	
	\pgfresetboundingbox
	\draw[black] (-\maxxy,-\maxxy) rectangle (\maxxy,\maxxy);
\end{tikzpicture}
				}
				\caption{}
				\label{subfig:voronoi_cells_exchange_hole}
			\end{subfigure}\hskip2ex%
			\begin{subfigure}{0.4\textwidth}
				\centering
				\resizebox{\textwidth}{!}{%
					\def\biglen{20cm} 
\tikzset{
	half plane/.style={ to path={
			($(\tikztostart)!.5!(\tikztotarget)!#1!(\tikztotarget)!\biglen!90:(\tikztotarget)$)
			-- ($(\tikztostart)!.5!(\tikztotarget)!#1!(\tikztotarget)!\biglen!-90:(\tikztotarget)$)
			-- ([turn]0,2*\biglen) -- ([turn]0,2*\biglen) -- cycle}},
	half plane/.default={1pt}
}

\def\maxxy{4} 

\begin{tikzpicture}
	\def\nuclei{(0,0),(-2.7,2.1),(0.2,3.3),(3.1,1.7),(3.5,-3.1),(-0.9,-3.2),(-3.3,-0.5)}
	
	\def\electricU{0.4,0.3}
	
	\begin{scope}
		\clip (-\maxxy,-\maxxy) rectangle (\maxxy,\maxxy);
		\fill[black] (0,0) circle (4*\biglen);
	\end{scope}
	
	\xintForpair #1#2 in \nuclei \do{
		\edef\nucleusa{#1,#2}
		\begin{scope}
			\edef\dist{10}
			\xintForpair \#3#4 in \nuclei \do{
				\edef\nucleusb{#3,#4}
				\ifx\nucleusa\nucleusb 
				\tikzstyle{myclip}=[]
				\else
				\tikzstyle{myclip}=[clip]
				\pgfmathsetmacro{\dist}{min(\dist,veclen(#3-#1,#4-#2))}
				\fi
				\path[myclip] (#3,#4) to[half plane] (#1,#2);
			}
			\clip (-\maxxy,-\maxxy) rectangle (\maxxy,\maxxy); 
			
			\fill[white] (#1,#2) circle (4*\biglen); 
			
			\filldraw[draw=Magenta,fill=Magenta!45,line width=2pt] (#1,#2) circle (\dist/2);
			
			\fill[fill=Red] (#1,#2) circle (3pt); 
			
			
		\end{scope}
	}
	
	\pgfresetboundingbox
	\draw[black] (-\maxxy,-\maxxy) rectangle (\maxxy,\maxxy);
\end{tikzpicture}
				}
				\caption{}
				\label{subfig:voronoi_cells_exchange_hole_errors}
			\end{subfigure}
			\caption{The residual potential after the exchange estimate. (\subref{subfig:voronoi_cells_exchange_hole}) The shaded part of each Voronoi cell $\Gamma_k$ carries the tail $\vert y - {\color{Red}R_k}\vert^{-2s}$ outside ${\color{Red}\tilde{B}_k}$. (\subref{subfig:voronoi_cells_exchange_hole_errors}) The exchange estimate uses the kinetic energy on ${\color{Magenta}B_k},$ and produces bounded errors there.}
			\label{fig:voronoi_exchange_hole}
		\end{figure}
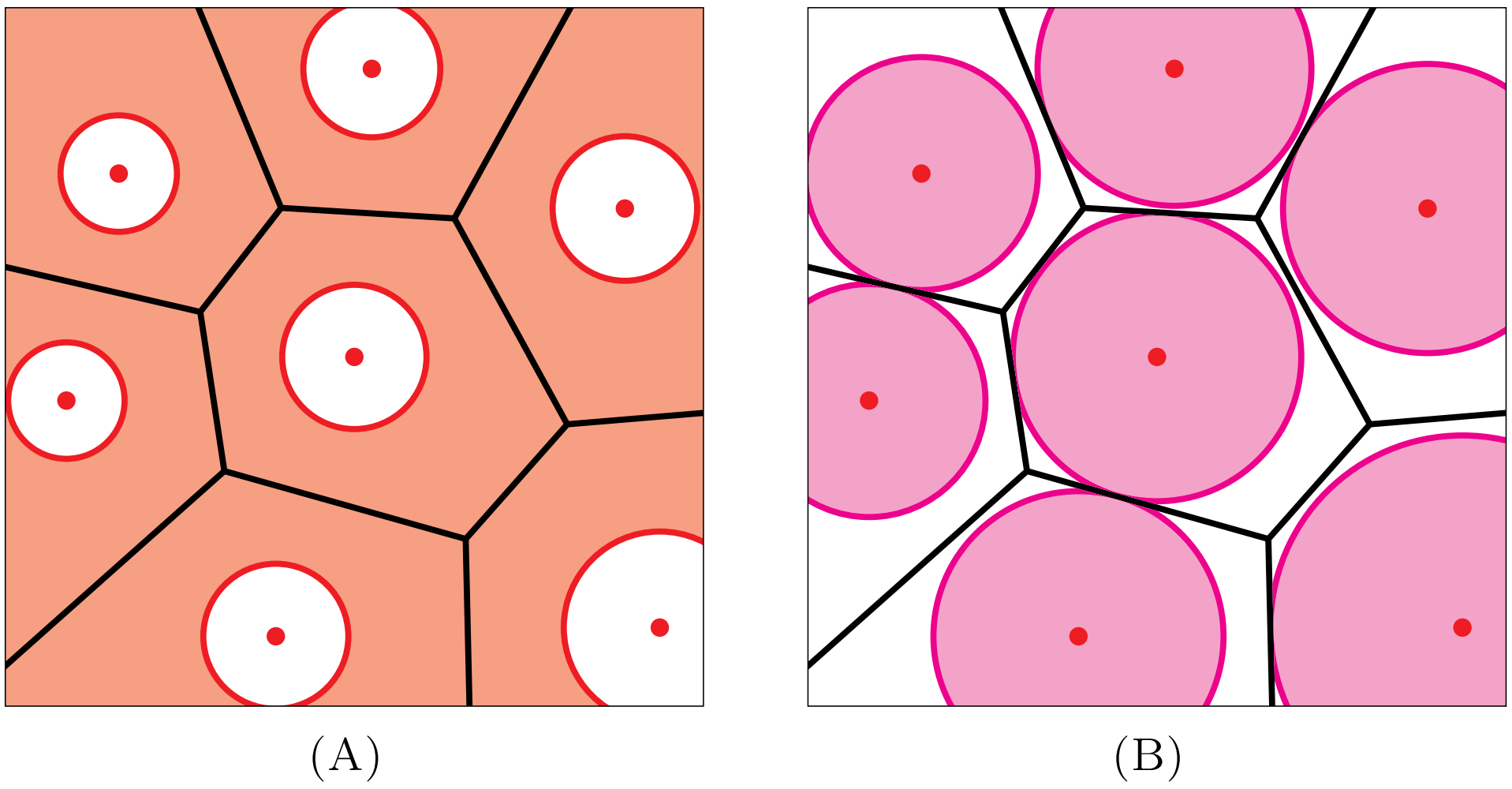

		Now, we split the kinetic part of $\tilde{H}_{M,L}$ into
		\begin{equation*}
			\mu C_{d,s}(-\Delta)^s + (1 - \mu C_{d,s})(-\Delta)^s,
		\end{equation*}
		where $C_{d,s}$ is the constant in \eqref{eq:domination_nearest_neighbour_nonnegativity_bound_1}. Thus, by requiring that $\mu$ satisfies the first condition in \eqref{eq:domination_nearest_neighbour_positivity_condition}, we obtain
		\begin{equation}
			\label{eq:domination_nearest_neighbour_nonnegativity_bound_2}
			\tilde{H}_{M,L} \geq \dfrac{1}{2}\sum_{i = 1}^M(-\Delta_{y_i})^s - \sum_{i = 1}^M\mu V(y_i) + \sum_{k = 1}^L\dfrac{\nu}{D_k^{2s}}.
		\end{equation}
		Up to now, it was essential that the variables $y_i$ and $R_k$ form an antisymmetric pair in order to apply Lemma~\ref{lemma:local_exchange_hole}. Next, we take the infimum over all $\bfRL\in\bbR^{dL}$ in the right of \eqref{eq:domination_nearest_neighbour_nonnegativity_bound_2}, and prove that the resulting operator is positive on $ H_\asym^s(\bbR^{dM})$. In other words, we seek to prove, for any $\bfRL$ and any density matrix $\gamma$ that satisfies $0 \leq \gamma \leq 1$,
		\begin{equation*}
			\Tr(((-\Delta)^s - 2\mu V)\gamma) \geq -\sum_{k = 1}^L\dfrac{2\nu}{D_k^{2s}}.
		\end{equation*}
		
		The Lieb--Thirring inequality yields
		\begin{equation*}
			\Tr(((-\Delta)^s - 2\mu V)\gamma) \gtrsim -\mu^{1 + \frac{d}{2s}}\int V^{1 + \frac{d}{2s}}.
		\end{equation*}
		The integral in the right is a sum of integrals over each Voronoi cell $\Gamma_k$. In each cell, recall that $V(y)$ is given by \eqref{eq:potential_voronoi_cell}. To obtain a bound, we omit the restriction that $y\in\Gamma_k$ and integrate, which yields
		\begin{equation*}
			\int_\bbRd V^{1 + \frac{d}{2s}} \lesssim \sum_{k = 1}^L\dfrac{1}{D_k^{2s}}.
		\end{equation*}
		Therefore, the Hamiltonian $\tilde{H}_{M,L}$ is positive if $\mu$ and $\nu$ fulfil \eqref{eq:domination_nearest_neighbour_positivity_condition}. This finishes the proof of Lemma~\ref{lemma:domination_nearest_neighbour_nonnegativity}.
	\end{proof}
	
	\subsection{Proof of Corollary~\ref{cor:domination_interaction_nearest_nuclei_sparse}}
	
	\label{subsec:domination_nearest_nuclei_sparse}
	
	To prove that Corollary~\ref{cor:domination_interaction_nearest_nuclei_sparse} follows from Proposition~\ref{prop:domination_nearest_neighbour_attraction}, we show that
	\begin{equation}
		\label{eq:domination_interaction_nearest_nuclei_sparse_proof}
		\sum_{i = 1}^M\int_{\bbR^{dL}}\d{\bfRL}\int_{\bbR^{dM}}\d{\bfyM}\dfrac{\vert\Psi(\bfRL,\bfyM)\vert^2}{\delta(y_i)^d} \lesssim \dfrac{L}{N}\Big(1 + \ln\dfrac{N}{L}\Big)\sum_{i = 1}^N\int_{\bbRdN}\d{\bfxN}\dfrac{\vert\Psi(\bfxN)\vert^2}{\tau_i^d}.
	\end{equation}
	We start with the identity \eqref{eq:domination_nearest_nuclei_identity}, and rewrite its right-hand side. Given $\bfxN$, denote by $\tau_{ij}$ the distance of a point $x_i$ to its $j$-th nearest neighbour. Then, the integrand in the right of \eqref{eq:domination_nearest_nuclei_identity} rewrites as
	\begin{equation*}
		{N \choose L}^{-1}\sum_{\substack{\bfI\subset\{1,\dots,N\}\\ \vert\bfI\vert = L, i\notin\bfI}}\delta_\bfI(x_i)^{-d} = \sum_{j = 1}^{N - L}\dfrac{a_j}{\tau_{ij}^d} \quad \textmd{with} \quad a_j = {N \choose L}^{-1}{N - j - 1 \choose L - 1}.
	\end{equation*}
	This is a consequence of the fact that, for a given pair $(i,j)$, the sets $\bfI$ satisfying $\delta_\bfI(x_i) = \tau_{ij}$ are the ones that contain the index of $x_i$'s $j$-th nearest neighbour, but none of its $j - 1$ nearest neighbours.
	
	As a result of
	\begin{equation*}
		a_1 \leq \dfrac{L}{N} \quad \textmd{and} \quad \dfrac{a_{j + 1}}{a_j} \leq \Big(1 - \dfrac{L}{2N}\Big),
	\end{equation*}
	these coefficients obey
	\begin{equation*}
		a_j \leq \dfrac{L}{N}e^{-L(j - 1)/(2N)}.
	\end{equation*}
	Moreover, we claim that
	\begin{equation}
		\label{eq:domination_interaction_nearest_nuclei_sparse_claim}
		\sum_{i = 1}^N\tau_{ij}^{-d} \lesssim \dfrac{1}{j}\sum_{i = 1}^N\tau_i^{-d}.
	\end{equation}
	In combination with the bound
	\begin{equation*}
		\sum_{j \geq 1}\dfrac{e^{-L(j - 1)/(2N)}}{j} \lesssim 1 + \ln(N/L)
	\end{equation*}
	and the identity \eqref{eq:domination_nearest_nuclei_identity}, this yields \eqref{eq:domination_interaction_nearest_nuclei_sparse_proof}.
	
	Our next objective is to prove \eqref{eq:domination_interaction_nearest_nuclei_sparse_claim}. Denote by $J_i$ the set of indices of the $j$ nearest neighbours of $x_i$. Let us show that
	\begin{equation}
		\label{eq:domination_interaction_nearest_nuclei_sparse_claim2}
		\tau_{ij}^{-d} \lesssim \dfrac{1}{j^2}\sum_{k\in J_i}\tau_k^{-d}.
	\end{equation}
	The balls of centre $x_k$ and radius $\tau_k/2$ are disjoint, and for any $k\in J_i$, they are contained in the ball of centre $x_i$ and radius $3\tau_{ij}/2$. In terms of volume, this means that
	\begin{equation*}
		\sum_{k \in J_i}\tau_k^d \lesssim \tau_{ij}^d.
	\end{equation*}
	Moreover, the Cauchy--Schwarz inequality gives
	\begin{equation*}
		j^2 \leq \Big(\sum_{k\in J_i}\tau_k^d\Big)\Big(\sum_{k\in J_i}\tau_k^{-d}\Big),
	\end{equation*}
	which implies \eqref{eq:domination_interaction_nearest_nuclei_sparse_claim2}. Here, we used that the set $J_i$ contains exactly $j$ elements.
	
	Finally we prove that \eqref{eq:domination_interaction_nearest_nuclei_sparse_claim2} implies \eqref{eq:domination_interaction_nearest_nuclei_sparse_claim}. To this end, we argue that any index $k$ belongs to at most $Cj$ sets $J_i$. For this, we cover the space $\bbRd$ by finitely many cones with vertex $x_k$ and opening strictly less than $\frac{\pi}{3}$. In each cone, at most $j$ points can have $x_k$ as one of their $j$ neighbours. Indeed, order the points in a given cone by increasing distance to $x_k$. Then, by the cosine rule, any point that comes after the $j$-th point is closer to the first $j$ points than to $x_k$. Therefore, summing the expression \eqref{eq:domination_interaction_nearest_nuclei_sparse_claim2} over $i\in\{1,\dots,N\}$ yields \eqref{eq:domination_interaction_nearest_nuclei_sparse_claim}, which concludes the proof of Corollary~\ref{cor:domination_interaction_nearest_nuclei_sparse}.
	
	\begin{figure}[ht]
		\centering
		\begin{subfigure}{0.4\textwidth}
			\centering
			\resizebox{\textwidth}{!}{%
				\def\biglen{20cm} 
\tikzset{
	half plane/.style={ to path={
			($(\tikztostart)!.5!(\tikztotarget)!#1!(\tikztotarget)!\biglen!90:(\tikztotarget)$)
			-- ($(\tikztostart)!.5!(\tikztotarget)!#1!(\tikztotarget)!\biglen!-90:(\tikztotarget)$)
			-- ([turn]0,2*\biglen) -- ([turn]0,2*\biglen) -- cycle}},
	half plane/.default={1pt}
}

\def\maxxy{4} 

\begin{tikzpicture}
	\def\nuclei{(0,0),(-2.7,2.1),(0.2,3.3),(3.1,1.7),(3.5,-3.1),(-0.9,-3.2),(-3.3,-0.5)}
	
	\def\nucleiNearest{(1.1,1.2),(-0.5,1.6),(-1.3,-1.1),(1.1,-1.3)}
	
	\begin{scope}
		\clip (-\maxxy,-\maxxy) rectangle (\maxxy,\maxxy);
		\fill[black] (0,0) circle (4*\biglen);
	\end{scope}
	
	\xintForpair #1#2 in \nuclei \do{
		\edef\nucleusa{#1,#2}
		\begin{scope}
			\xintForpair \#3#4 in \nuclei \do{
				\edef\nucleusb{#3,#4}
				\ifx\nucleusa\nucleusb\relax 
				\tikzstyle{myclip}=[];
				\else
				\tikzstyle{myclip}=[clip];
				\fi;
				\path[myclip] (#3,#4) to[half plane] (#1,#2);
			}
			\def\distMax{0}
			\xintForpair \#3#4 in \nucleiNearest \do{
				\edef\nucleusb{#3,#4}
				\ifx\nucleusa\nucleusb\relax 
				\tikzstyle{myclip}=[];
				\else
				\tikzstyle{myclip}=[clip];
				\fi;
				\pgfmathsetmacro{\distMax}{max(\distMax,veclen(#3,#4))};
				\path[myclip] (#3,#4) to[half plane] (#1,#2);
			}
			\clip (-\maxxy,-\maxxy) rectangle (\maxxy,\maxxy); 
			\fill[white] (#1,#2) circle (4*\biglen); 
			
			\draw[draw=Red,fill=Red!45,line width=2pt] (0,0) circle (3*\distMax/2);
			
			\edef\nucleusnull{0,0}
			\ifx\nucleusa\nucleusnull\relax
			\fill[fill=Red] (#1,#2) circle (3pt);
			\else
			\fill[fill=black] (#1,#2) circle (3pt);
			\fi
		\end{scope}
	}
	
	\xintForpair #1#2 in \nucleiNearest \do{
		\edef\nucleusa{#1,#2}
		\begin{scope}
			\edef\dist{10}
			\xintForpair \#3#4 in \nuclei \do{
				\edef\nucleusb{#3,#4}
				\ifx\nucleusa\nucleusb\relax 
				\tikzstyle{myclip}=[];
				\else
				\tikzstyle{myclip}=[clip];
				\pgfmathsetmacro{\dist}{min(\dist,veclen(#3-#1,#4-#2))};
				\fi;
				\path[myclip] (#3,#4) to[half plane] (#1,#2);
			}
			\def\distMax{0}
			\xintForpair \#3#4 in \nucleiNearest \do{
				\edef\nucleusb{#3,#4}
				\ifx\nucleusa\nucleusb\relax 
				\tikzstyle{myclip}=[];
				\else
				\tikzstyle{myclip}=[clip];
				\pgfmathsetmacro{\dist}{min(\dist,veclen(#3-#1,#4-#2))};
				\fi;
				\pgfmathsetmacro{\distMax}{max(\distMax,veclen(#3,#4))};
				\path[myclip] (#3,#4) to[half plane] (#1,#2);
			}
			\clip (-\maxxy,-\maxxy) rectangle (\maxxy,\maxxy); 
			
			\fill[fill=white] (#1,#2) circle (4*\biglen); 
			
			\draw[draw=Red,fill=Red!45,line width=2pt] (0,0) circle (3*\distMax/2);
			
			\filldraw[draw=Magenta,fill=Magenta!45,line width=2pt] (#1,#2) circle (\dist/2);
			\fill[fill=Magenta] (#1,#2) circle (3pt); 
		\end{scope}
	}

	\pgfresetboundingbox
	\draw[black] (-\maxxy,-\maxxy) rectangle (\maxxy,\maxxy);
\end{tikzpicture}
			}
			\caption{}
			\label{subfig:voronoi_cells_domination_sparse}
		\end{subfigure}\hskip2ex%
		\begin{subfigure}{0.4\textwidth}
			\centering
			\resizebox{\textwidth}{!}{%
				\def\biglen{20cm} 
\tikzset{
	half plane/.style={ to path={
			($(\tikztostart)!.5!(\tikztotarget)!#1!(\tikztotarget)!\biglen!90:(\tikztotarget)$)
			-- ($(\tikztostart)!.5!(\tikztotarget)!#1!(\tikztotarget)!\biglen!-90:(\tikztotarget)$)
			-- ([turn]0,2*\biglen) -- ([turn]0,2*\biglen) -- cycle}},
	half plane/.default={1pt}
}

\def\maxxy{4} 

\begin{tikzpicture}
	\draw[black,line width=2pt] (-\maxxy,0) -- (\maxxy,\maxxy);
	\draw[black,line width=2pt] (-\maxxy,0) -- (\maxxy,-\maxxy);
	
	\fill[fill=Red] (-\maxxy,0) circle (3pt);
	
	\fill[fill=Magenta] (-3.2,0.2) circle (3pt);
	\fill[fill=Magenta] (-2.4,-0.6) circle (3pt);
	\fill[fill=Magenta] (-1.9,0.8) circle (3pt);
	\fill[fill=Magenta] (-0.4,0.4) circle (3pt);
	
	\fill[fill=Blue] (1.2,0.6) circle (3pt);
	\fill[fill=Blue] (1.9,1.3) circle (3pt);
	\fill[fill=Blue] (2.4,-0.8) circle (3pt);
	\fill[fill=Blue] (3.1,0.4) circle (3pt);
	\fill[fill=Blue] (3.7,-1.7) circle (3pt);
	\fill[fill=Blue] (3.2,-3.4) circle (3pt);
	\fill[fill=Blue] (2.9,2.8) circle (3pt);
	\fill[fill=Blue] (1.9,-2.3) circle (3pt);
	
\end{tikzpicture}
			}
			\caption{}
			\label{subfig:cone}
		\end{subfigure}
		\caption{(\subref{subfig:voronoi_cells_domination_sparse}) The disjoint balls in the volume comparison. (\subref{subfig:cone}) Cone with vertex ${\color{Red}x_k}$. The {\color{Magenta}magenta} points are ${\color{Red}x_k}$'s four nearest neighbours. The {\color{Blue}blue} points are all closer to the {\color{Magenta}magenta} points than to ${\color{Red}x_k}$.}
	\end{figure}
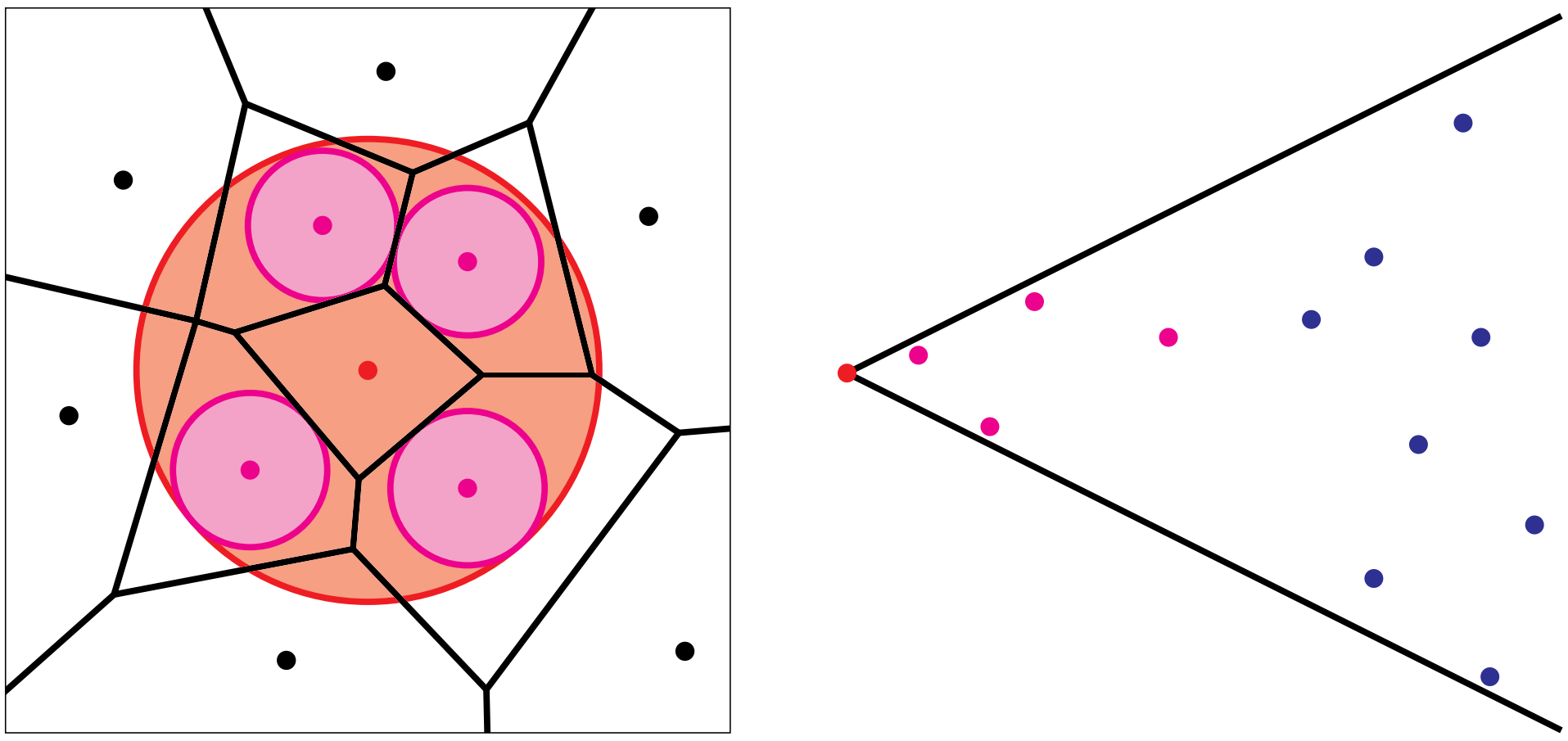
	
	\subsection{Fractional IMS localisation formula}
	
	\label{subsec:fractional_ims}
	
	\begin{lemma}[Fractional IMS localisation formula]
		\label{lemma:fractional_ims_localisation}
		Let $d \geq 1$ and $s > 0$. Let $\Omega$ be a smooth, bounded and open domain in $\bbRd$. Let $\chi:\bbRd\rightarrow[0,1]$ be a smooth function supported in a compact subset of $\Omega$. Then,
		\begin{equation}
			\label{eq:fractional_ims_localisation_formula}
			\chi(-\Delta)^s\chi \lesssim (-\Delta)_{\vert\Omega}^s + \1_\Omega,
		\end{equation}
		where the implicit constant depends only on $d, s, \Omega$ and on
		\begin{equation*}
			\sup\{\Vert\partial^\bfalpha\chi\Vert_{L^\ii}: \bfalpha\in\{0,1,2,\dots\}^d, \vert\bfalpha\vert \leq s\}.
		\end{equation*}
	\end{lemma}
	
	Denote by $\eta$ the unique nonnegative smooth function defined by the relation $\chi^2 + \eta^2 = 1$. Lemma \ref{lemma:fractional_ims_localisation} primarily results from the fact that, for any $s > 0$, there exists $t\in[0,s)$ such that
	\begin{equation}
		\label{eq:fractional_ims_localisation_formula_local}
		\chi(-\Delta)^s_{\vert\Omega}\chi + \eta(-\Delta)^s_{\vert\Omega}\eta - (-\Delta)_{\vert\Omega}^s \lesssim \chi(-\Delta)_{\vert\Omega}^t\chi + \eta(-\Delta)_{\vert\Omega}^t\eta + \1_\Omega.
	\end{equation}
	When $s = 1$, this is an immediate consequence of the standard IMS localisation formula (cf. \cite[Theorem 3.2]{CyconFroKirSim87})
	\begin{equation*}
		(-\Delta) = \chi(-\Delta)\chi + \eta(-\Delta)\eta - \vert\nabla\chi\vert^2 - \vert\nabla\eta\vert^2,
	\end{equation*}
	and, when $0 < s < 1$, it follows from the representation \eqref{eq:fractional_Laplacian_quadratic_form_general_power} and the identity
	\begin{multline}
		\label{eq:fractional_ims_localisation_formula_proof}
		\vert(\chi \varphi)(y) - (\chi \varphi)(z)\vert^2 + \vert(\eta \varphi)(y) - (\eta \varphi)(z)\vert^2 - \vert \varphi(y) - \varphi(z)\vert^2\\
		= [(\chi(y) - \chi(z))^2 + (\eta(y) - \eta(z))^2]\Re(\overline{\varphi(y)}\varphi(z)),
	\end{multline}
	which goes back to a suggestion of Michael Loss that was used in \cite{LiebYau88}. In both cases, we can take $t = 0$. The proof for $s > 1$ is much more involved and was given in \cite[Lemma 14]{LundholmNamPor16}; it also relies on \eqref{eq:fractional_ims_localisation_formula_proof}, as well as on the representations \eqref{eq:fractional_Laplacian_quadratic_form_integer_power} and \eqref{eq:fractional_Laplacian_quadratic_form_general_power}.
	
	Before we provide the proof of Lemma~\ref{lemma:fractional_ims_localisation}, we recall the following well-known result; see for example \cite[Theorem 7.41]{AdamsFou03}, \cite[Theorem 13.17]{Leoni17} or \cite[Theorem 11.57]{Leoni17b}.
	
	\begin{lemma}[Extension of Sobolev spaces]
		\label{lemma:extension_sobolev_spaces}
		Let $d \geq 1$ and $s > 0$. Let $\Omega$ be a smooth, bounded and open domain in $\bbRd$. Then, there exists a continuous linear operator $T:H^s(\Omega) \rightarrow H^s(\bbRd)$ such that, for all $u\in H^s(\Omega)$, the functions $T(u)$ and $u$ coincide almost everywhere on $\Omega$. In addition, for all $\varphi\in H^s(\Omega)$,
		\begin{equation*}
			\Vert \varphi\Vert_{H^s(\Omega)} \leq \Vert T(\varphi)\Vert_{H^s(\bbRd)} \lesssim \Vert \varphi\Vert_{H^s(\Omega)},
		\end{equation*}
		where the implicit constant depends only on $d, s$ and $\Omega$.
	\end{lemma}
	
	\begin{proof}[Proof of Lemma \ref{lemma:fractional_ims_localisation}]
		Throughout this proof, the implicit constant implied by $\lesssim$ depends on $\Omega$ in addition to $d$ and $s$.
		
		Using Lemma \ref{lemma:extension_sobolev_spaces} and the Hölder inequality in Fourier space, we get, for any $\varepsilon > 0$,
		\begin{equation*}
			(-\Delta)_{\vert\Omega}^t \leq \varepsilon(-\Delta)_{\vert\Omega}^s + C_\varepsilon\1_\Omega.
		\end{equation*}
		Taking $\varepsilon$ small enough and inserting this into \eqref{eq:fractional_ims_localisation_formula_local} yields
		\begin{equation*}
			\chi(-\Delta)^s_{\vert\Omega}\chi \lesssim (-\Delta)_{\vert\Omega}^s + \1_\Omega.
		\end{equation*}
		Here, we used the nonnegativity of the operator $(-\Delta)_{\vert\Omega}^s$. When $s$ is an integer, it is clear from \eqref{eq:fractional_Laplacian_quadratic_form_integer_power} and the fact that $\chi$ is compactly supported in $\Omega$ that
		\begin{equation*}
			\chi(-\Delta)^s\chi = \chi(-\Delta)_{\vert\Omega}^s\chi,
		\end{equation*}
		which concludes the proof of Lemma \ref{lemma:fractional_ims_localisation} in that case. Likewise, when $s$ is not an integer, we use the simple estimate
		\begin{equation*}
			\iint_{\bbRd\times(\bbRd\setminus\Omega)}\dy\dz\dfrac{\vert\partial^\bfalpha(\chi \varphi)(y) - \partial^\bfalpha(\chi \varphi)(z)\vert^2}{\vert y - z\vert^{d + 2\sigma}} \lesssim \int_{\bbRd}\dy\vert\partial^\bfalpha(\chi \varphi)(y)\vert^2
		\end{equation*}
		and the identities \eqref{eq:fractional_Laplacian_quadratic_form_integer_power} and \eqref{eq:fractional_Laplacian_quadratic_form_general_power} to deduce
		\begin{equation*}
			\chi(-\Delta)^s\chi - \chi(-\Delta)_{\vert\Omega}^s\chi \lesssim \chi(-\Delta)^m\chi,
		\end{equation*}
		where $m$ denotes the largest integer such that $m \leq s$. An application of the Hölder inequality finishes the proof of Lemma \ref{lemma:fractional_ims_localisation}.
	\end{proof}
	
	\subsection{Hardy for antisymmetric wavefunctions}
	
	\label{subsec:hardy_antisymmetric}
	
	The proof of Lemma~\ref{lemma:hardy_fermionic_non_local} is an adaptation of \cite[Lemma 4.6]{HoffmannHofLapTid08}.
	
	\begin{lemma}
		\label{lemma:hardy_fermionic_non_local}
		Let $d \geq 1$ and $0 < s < \frac{d + 2}{2}$. Then, for any $w \in H_\asym^s(\bbR^{2d})$,
		\begin{equation*}
			\iint_{\bbR^{2d}}\dy\dz\dfrac{\vert w(y,z)\vert^2}{\vert y - z\vert^{2s}} \lesssim \iint_{\bbR^{2d}}\dy\dz\vert(-\Delta_z)^{s/2}w(y,z)\vert^2.
		\end{equation*}
	\end{lemma}
	
	\begin{proof}[Proof of Lemma~\ref{lemma:hardy_fermionic_non_local}]
		We start by passing to relative coordinates using the change of variables
		\begin{equation}
			\label{eq:change_of_variables_relative}
			c = \dfrac{y + z}{2} \quad \textmd{and} \quad r = \dfrac{y - z}{2}.
		\end{equation}
		Define the function
		\begin{equation*}
			\tilde{w}:(c,r) \longmapsto w(c + r, c - r).
		\end{equation*}
		Then,
		\begin{equation*}
			\iint_{\bbR^{2d}}\dy\dz\dfrac{\vert w(y,z)\vert^2}{\vert y - z\vert^{2s}} \simeq \iint_{\bbR^{2d}}\dc\dr\dfrac{\vert\tilde{w}(c,r)\vert^2}{\vert r\vert^{2s}}.
		\end{equation*}
		Moreover, since the function $\tilde{w}$ is odd with respect to $r$, namely $\tilde{w}(c,-r) = -\tilde{w}(c,r)$, an application of \eqref{eq:hardy_odd_functions} gives
		\begin{equation*}
			\iint_{\bbR^{2d}}\dc\dr\dfrac{\vert\tilde{w}(c,r)\vert^2}{\vert r\vert^{2s}} \lesssim \iint_{\bbR^{2d}}\dc\dr\vert(-\Delta_r)^{s/2}\tilde{w}(c,r)\vert^2.
		\end{equation*}
		By rewriting the right-hand side in Fourier space and reversing the change of variables \eqref{eq:change_of_variables_relative}, we get
		\begin{equation*}
			\iint_{\bbR^{2d}}\dy\dz\dfrac{\vert w(y,z)\vert^2}{\vert y - z\vert^{2s}} \lesssim \iint_{\bbR^{2d}}\d{\xi}\d{\zeta}\vert\xi - \zeta\vert^{2s}\vert\hat{w}(\xi,\zeta)\vert^2 \lesssim \iint_{\bbR^{2d}}\d{\xi}\d{\zeta}(\vert\xi\vert^{2s} + \vert\zeta\vert^{2s})\vert\hat{w}(\xi,\zeta)\vert^2.
		\end{equation*}
		Moreover, by symmetry of $\vert\hat{w}\vert$, we may replace the prefactor $\vert\xi\vert^{2s}$ by $\vert\zeta\vert^{2s}$ without changing the value of the integral. Therefore, Lemma~\ref{lemma:hardy_fermionic_non_local} follows from an application of Plancherel's identity.
	\end{proof}
	
	\subsection{Proof of Lemma \ref{lemma:local_exchange_hole}}
	
	\label{subsec:local_exchange_hole}

	Let $w\in H^s_\asym(\bbR^{2d})$ be fixed. Let $\varphi$ be a smooth function that satisfies $0 \leq \varphi \leq 1$ with 
	\begin{equation*}
		\varphi(x) = 1 \quad \textmd{when $\vert x\vert \leq \varepsilon/3$} \quad \textmd{and} \quad \varphi(x) = 0 \quad \textmd{when $\vert x\vert \geq \eta/3$.}
	\end{equation*}
	Define
	\begin{equation}
		\label{eq:smooth_symmetric_cut_off}
		\chi(y,z) = \int_{\bbRd}\du\dfrac{\varphi(\frac{y - u}{\lambda(u)})\varphi(\frac{z - u}{\lambda(u)})}{\lambda(u)^d},
	\end{equation}
	where the integrand should be interpreted as zero if $\lambda(u) = 0$. We claim that this function is such that
	\begin{equation}
		\label{eq:hardy_fermionic_localisation}
		\int_\bbRd\dy\int_{B_y^{(\eta)}}\dz\dfrac{\vert w(y,z)\vert^2}{\vert y - z\vert^{2s}} \lesssim \iint_{\bbR^{2d}}\dy\dz\dfrac{\vert(\chi w)(y,z)\vert^2}{\vert y - z\vert^{2s}} + \int_\bbRd\dy\int_{B_y^{(\eta)}}\dz\dfrac{\vert w(y,z)\vert^2}{\lambda(y)^{2s}}.
	\end{equation}
	Furthermore, we also claim that, for any given $y\in\bbRd$, the function $\chi(y,\cdot)$ is supported in $B_y^{(\eta)}$ and it satisfies
	\begin{equation}
		\label{eq:hardy_fermionic_cutoff_regularity}
		\Vert\partial_z^\bfalpha\chi(y,z)\Vert_{L^\ii_z} \lesssim \lambda(y)^{-\vert\bfalpha\vert},
	\end{equation}
	for any multi-index $\bfalpha \in\{0,1,2,\dots\}^d$. Here, the implicit constant does not depend on $y$. Therefore, an application of Lemma~\ref{lemma:hardy_fermionic_non_local} to the antisymmetric function $\chi w$ followed by an application of Lemma~\ref{lemma:fractional_ims_localisation} in the $z$ variable yields
	\begin{align*}
		\iint_{\bbR^{2d}}\dy\dz\dfrac{\vert(\chi w)(y,z)\vert^2}{\vert y - z\vert^{2s}} &\lesssim \iint_{\bbR^{2d}}\dy\dz\vert(-\Delta_z)^{s/2}(\chi w)(y,z)\vert^2\\
		&\lesssim \int_\bbRd\dy\langle w(y,\cdot),(-\Delta_{B_y^{(\eta)}})^sw(y,\cdot)\rangle + \int_\bbRd\dy\int_{B_y^{(\eta)}}\dz\dfrac{\vert w(y,z)\vert^2}{\lambda(y)^{2s}}.
	\end{align*}
	Combining this with \eqref{eq:hardy_fermionic_localisation} gives \eqref{eq:hardy_fermionic}. Thus, what remains is to prove the previous claims.
	
	We begin by proving \eqref{eq:hardy_fermionic_localisation}. This follows from the fact that the function $\chi$ satisfies
	\begin{equation}
		\label{eq:hardy_fermionic_cutoff_lower_bound}
		\chi(y,z) \geq C > 0,
	\end{equation}
	when
	\begin{equation}
		\label{eq:hardy_fermionic_cutoff_lower_bound_condition}
		\vert y - z\vert \leq \varepsilon \lambda(y)/9,
	\end{equation}
	and that, otherwise, we have the trivial bound
	\begin{equation*}
		\int_\bbRd\dy\int_{B_y^{(\eta)}\setminus B_y^{(\varepsilon/9)}}\dz\dfrac{\vert w(y,z)\vert^2}{\vert y - z\vert^{2s}} \lesssim \int_\bbRd\dy\int_{B_y^{(\eta)}}\dz\dfrac{\vert w(y,z)\vert^2}{\lambda(y)^{2s}}.
	\end{equation*}
	Suppose \eqref{eq:hardy_fermionic_cutoff_lower_bound_condition} and let us prove \eqref{eq:hardy_fermionic_cutoff_lower_bound}. To this end, we restrict the $u$-integral in \eqref{eq:smooth_symmetric_cut_off} to the set
	\begin{equation}
		\label{eq:smooth_symmetric_cut_off_set_restriction}
		\{u\in\bbRd: \vert y - u\vert \leq \varepsilon \lambda(u)/9\}.
	\end{equation}
	Thanks to \eqref{eq:adaptive_smearing_contraction} and \eqref{eq:hardy_fermionic_cutoff_lower_bound_condition}, this implies
	\begin{equation*}
		\vert y - z\vert \leq \varepsilon\lambda(u)/3 \quad \textmd{and} \quad \lambda(u) \lesssim \lambda(y).
	\end{equation*}
	Therefore, the numerator in \eqref{eq:smooth_symmetric_cut_off} equals $1$ on the set \eqref{eq:smooth_symmetric_cut_off_set_restriction}, from which \eqref{eq:hardy_fermionic_cutoff_lower_bound} readily follows.
	
	Next, we prove that, for any fixed $y\in\bbRd$, the function $\chi(y,\cdot)$ is supported in the ball $B_y^{(\eta)}$ and satisfies \eqref{eq:hardy_fermionic_cutoff_regularity}. By definition of $\varphi$, the integrand in \eqref{eq:smooth_symmetric_cut_off} is nonzero only if
	\begin{equation*}
		\vert y - u\vert \leq \eta \lambda(u)/3 \quad \textmd{and} \quad \vert z - u\vert \leq \eta \lambda(u)/3.
	\end{equation*}
	Using \eqref{eq:adaptive_smearing_contraction}, this implies that the integrand in \eqref{eq:smooth_symmetric_cut_off} can be nonzero only if
	\begin{equation*}
		\vert y - z\vert \leq \eta \lambda(y),
	\end{equation*}
	which means that $\chi(y,\cdot)$ is supported in $B_y^{(\eta)}$.
	
	\section{Upper bound}
	
	\label{sec:upper_bound}
	
	In this section, we prove the upper bound in Theorem \ref{th:main_theorem}. Namely, we show
	\begin{equation}
		\label{eq:main_result_limsup}
		\limsup_{N\rightarrow\infty}(\ln N)\kappa_N^{(d,d/2)} \leq \dfrac{2dc_d^\TF}{\vert\bbS^{d-1}\vert}.
	\end{equation}
	This is a generalisation of \cite[Proposition 15]{FrankHofLapSol24}. Although the overall proof strategy is the same, some technical adaptations are needed, and we therefore provide the full proof.
	
	\begin{figure}[ht]
		\centering
		\begin{subfigure}{0.4\textwidth}
			\centering
			\resizebox{\textwidth}{!}{%
				\begin{tikzpicture}
	\foreach \i in {0,...,26}
	\foreach \j in {0,...,26}
	{
		\tikzmath{
			\x = \i*0.25;
			\y = \j*0.25;
		}
		\pgfmathparse{sqrt((\x - 3.25)^2 + (\y - 3.25)^2) < 2.5}
		\ifnum \pgfmathresult=0
		\fill[color=Gray!50] (\x,\y) circle (1.5pt);
		\else
		\fill[color=Red] (\x,\y) circle (1.5pt);
		\fi
	}
	\fill[color=Blue] (3.25,3.25) circle (2.5pt);
	
	\draw[color=Black, very thick] (3.25,3.25) circle (2.5);
\end{tikzpicture}
			}
		\end{subfigure}
		\caption{The set $\cN$. Grey dots represent unoccupied lattice points, and {\color{Red}red} dots points of $\cN$ with the origin marked in {\color{Blue}blue}. The black circle is the boundary of the ball of radius $\kF$.}
	\label{fig:fermi_ball}
	\end{figure}
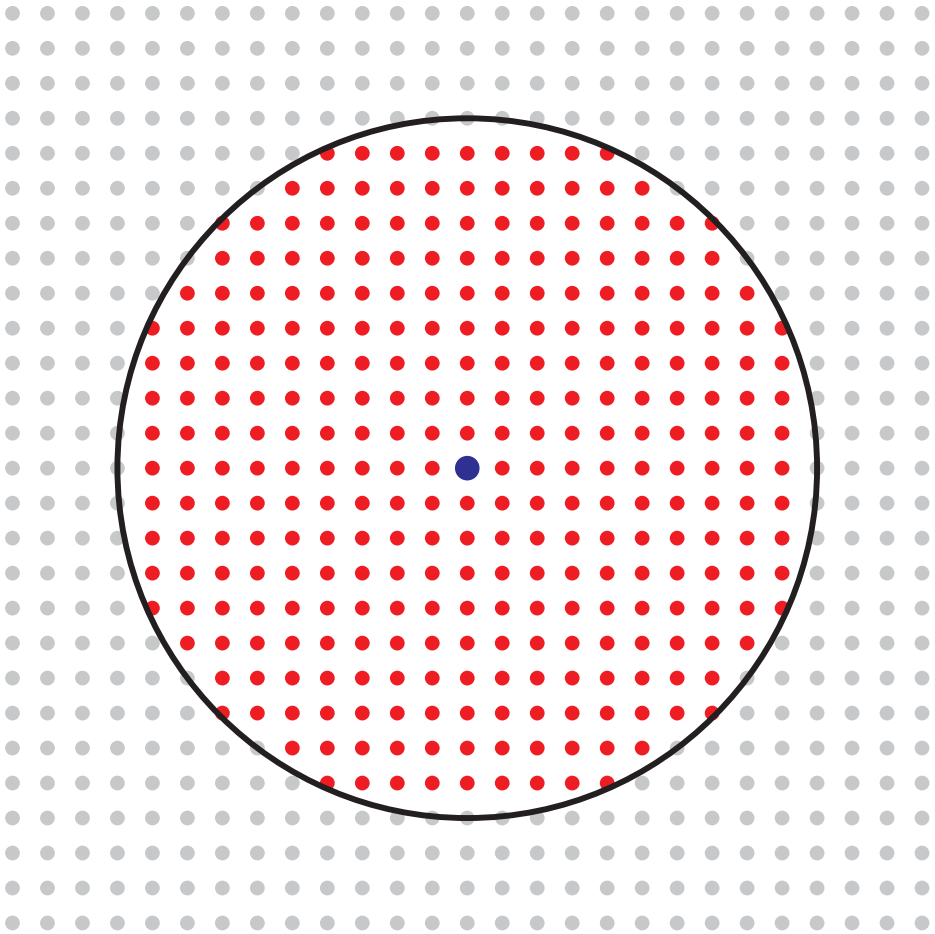
	
	\subsection{Trial state construction}
	
	To bound $\kappa_N^{(d,d/2)}$ from above, we construct an antisymmetric trial wavefunction $\Psi$ on $\bbRdN$. To this end, we introduce two parameters $L$ and $\kF$ that will depend on $N$; we omit this dependence for the sake of readability. These parameters will be chosen such that, for any given $N$, there exists a set $\cN$ of cardinality $N$ that satisfies the inclusions
	\begin{equation*}
		\left\{\xi\in 2\pi\bbZd/L: \vert \xi\vert < \kF\right\} \subset \cN \subset \left\{\xi\in 2\pi\bbZd/L: \vert \xi\vert \leq \kF\right\}
	\end{equation*}
	(see Figure~\ref{fig:fermi_ball}). This implies
	\begin{equation}
		\label{eq:upper_bound_number_particles_fermi_ball}
		N \sim \dfrac{\vert\bbB^d\vert}{(2\pi)^d}(\kF L)^d.
	\end{equation}
	Set $\Lambda_L = (-L/2,L/2)^d$.
	
	Ideally, our trial state would be a ground state of the free Fermi gas in the periodic box $\Lambda_L$, and the result would follow by taking a thermodynamic limit. However, we cannot use this state directly since $\kappa_N^{(d,d/2)}$ is defined by a variational problem on the whole space $\bbRdN$. Instead, we use Slater determinants built from plane waves restricted to $\Lambda_L$ with momenta in $\cN$. We follow the same construction as that of \cite[Proposition 15]{FrankHofLapSol24}, which originates from \cite[Section 2.7]{GontierLewNaz21}; see also \cite[Lemma 7.21]{FrankLapWei22}. 
		
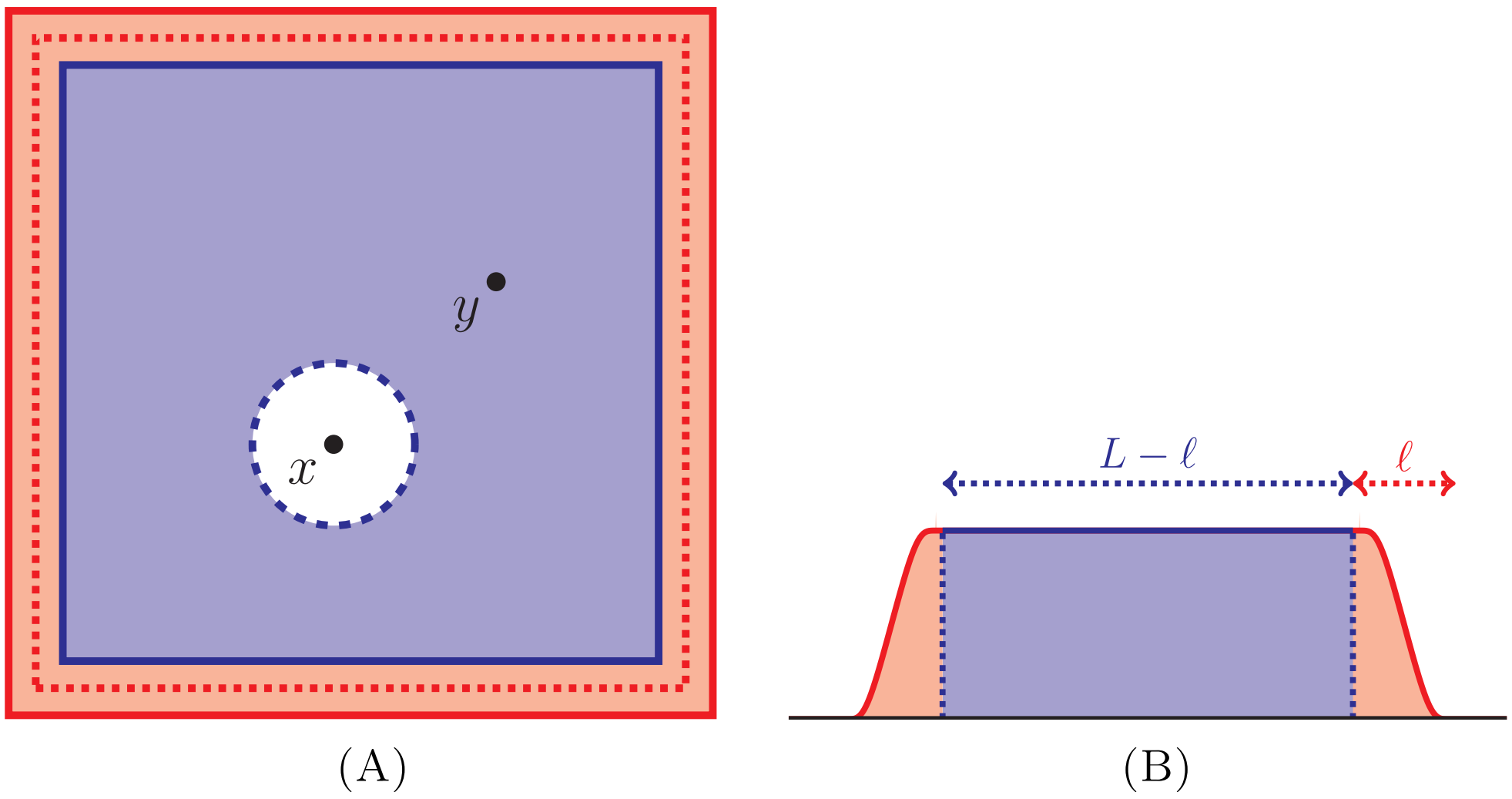
\begin{figure}[ht]
		\centering
		\begin{subfigure}{0.4\textwidth}
			\centering
			\resizebox{\textwidth}{!}{%
				\begin{tikzpicture}
	\draw[color=Red, fill=Red!35, line width=2pt] (0,0) -- (6.5,0) -- (6.5,6.5) -- (0,6.5) -- cycle;
	
	\draw[color=Red, dotted, line width=2pt] (0.25,0.25) -- (6.25,0.25) -- (6.25,6.25) -- (0.25,6.25) -- cycle;
	
	\draw[color=Blue, fill=Blue!35, line width=2pt] (0.5,0.5) -- (6,0.5) -- (6,6) -- (0.5,6) -- cycle;
	
	\draw [color=Blue, fill=white, dashed, line width=2pt] (3,2.5) circle (0.75);
	
	\node[color=Black,anchor=north east](a) at (3,2.5) {\large $x$};
	\fill[fill=Black] (3,2.5) circle (2.5pt);
	
	\node[color=Black,anchor=north east](a) at (4.5,4) {\large $y$};
	\fill[fill=Black] (4.5,4) circle (2.5pt);
\end{tikzpicture}
			}
			\caption{}
			\label{subfig:thermodynamic_box}
		\end{subfigure}\hskip2ex%
		\begin{subfigure}{0.4\textwidth}
			\centering
			\resizebox{\textwidth}{!}{%
				\begin{tikzpicture}
	\pgfmathdeclarefunction{cutoffbump}{1}{%
		\pgfmathparse{max(#1,0)}%
		\pgfmathfloatifflags{\pgfmathresult}{0}{%
			\pgfmathparse{0}%
		}{%
			\pgfmathparse{exp(-1/(#1))}%
		}%
	}
	
	\begin{axis}
		[
		hide axis,
		xmin=-1.4, xmax=1.4,
		ymin=0, ymax=2,
		xtick=\empty,
		ytick=\empty,
		samples=400,
		domain=-1.4:1.4,
		width=10cm,
		height=6cm,
		]
		
		\addplot[draw=none, mark=none, fill=Blue!35, domain=-0.8:0.8, samples=2]
		{1} \closedcycle;
		
		\addplot[draw=none, mark=none, fill=Red!35, domain=-1.2:-0.8, samples=201]
		{cutoffbump((1.2-abs(x))/0.4)/
			(cutoffbump((1.2-abs(x))/0.4)
			+ cutoffbump((abs(x)-0.8)/0.4))} \closedcycle;
		
		\addplot[draw=none, mark=none, fill=Red!35, domain=0.8:1.2, samples=201]
		{cutoffbump((1.2-abs(x))/0.4)/
			(cutoffbump((1.2-abs(x))/0.4)
			+ cutoffbump((abs(x)-0.8)/0.4))} \closedcycle;

		\addplot[line width=2pt, Red, mark=none]
		{cutoffbump((1.2-abs(x))/0.4)/
			(cutoffbump((1.2-abs(x))/0.4)
			+ cutoffbump((abs(x)-0.8)/0.4))};
			
		\addplot[line width=2pt, Blue, mark=none, domain=-0.8:0.8, samples=2]
		{1};
		
		\draw[line width=2pt, Blue, dotted] (-0.8,0) -- (-0.8,1);
		\draw[line width=2pt, Blue, dotted] (0.8,0) -- (0.8,1);
		
		\draw[line width=2pt, <->, Blue, dotted] (-0.8,1.25) -- (0.8,1.25);
		\draw[line width=2pt, <->, Red, dotted] (0.8,1.25) -- (1.2,1.25);
		
		\node[Blue, anchor=south] at (0,1.25) {\large $L - \ell$};
		\node[Red, anchor=south] at (1,1.25) {\large $\ell$};
	
		\addplot[line width=2pt, Black]
		{0};
		
	\end{axis}
\end{tikzpicture}
			}
			\caption{}
			\label{subfig:smooth_cut_off}
		\end{subfigure}
		\caption{(\subref{subfig:thermodynamic_box}) The boxes ${\color{Blue}\Lambda_{L - \ell}}$, ${\color{Red}\Lambda_L}$ and ${\color{Red}\Lambda_{L + \ell}}$. The Slater determinant $\Psi$ is built from plane waves on the box ${\color{Red}\Lambda_L}$ (dotted). To extend them to $\bbRd$, these plane waves are multiplied by a smooth function, illustrated in \subref{subfig:smooth_cut_off}, that is equal to $1$ inside ${\color{Blue}\Lambda_{L-\ell}}$ and to $0$ outside ${\color{Red}\Lambda_{L + \ell}}$. The set $\Omega$ consists of pairs of points $x,y\in{\color{Blue}\Lambda_{L-\ell}}$ whose relative distance is at least $\kF^{-1}$ (illustrated by the dashed {\color{Blue}blue} circle).}
		\label{fig:trial_state}
	\end{figure}

	Let $\ell > 0$ be a fixed parameter satisfying $\ell \ll L$. Let $\chi$ be a nonnegative smooth function with compact support in $(-1/2,1/2)^d$ such that $\int\chi = 1$. In addition, assume that $\sqrt{\chi}$ is also a smooth function. Set $\chi_\ell = \ell^{-d}\chi(\ell^{-1}\cdot)$ and, for any given $\xi\in 2\pi\bbZd/L$, define
	\begin{equation*}
		\varphi_\xi:x\in\bbRd \longmapsto L^{-d/2}\sqrt{\1_{\Lambda_L}\ast\chi_\ell}(x)e^{\ui \xi\cdot x}.
	\end{equation*}
	As $\xi$ ranges over $2\pi\bbZd/L$, these functions form an orthonormal family in $L^2(\bbRd)$. Indeed, using that 
	\begin{equation*}
		\widehat{\chi_\ell}(0) = (2\pi)^{-d/2} \quad \textmd{and} \quad \widehat{\1_{\Lambda_L}}(\xi) = (2\pi)^{-d/2}L^d\delta_{\xi,0} \quad \textmd{for any $\xi\in 2\pi\bbZd/L$}
	\end{equation*}
	(see \cite[Lemma 7.21]{FrankLapWei22}), we obtain, for all $\xi,\zeta\in2\pi\bbZd/L$,
	\begin{equation*}
		\langle\varphi_\xi,\varphi_\zeta\rangle = \dfrac{1}{L^d}\int_{\bbRd}\dx\1_{\Lambda_L}\ast\chi_\ell(x)e^{-\ui(\xi - \zeta)\cdot x} = \dfrac{(2\pi)^d}{L^d}\widehat{\1_{\Lambda_L}}(\xi - \zeta)\widehat{\chi_\ell}(\xi - \zeta) = \delta_{\xi,\zeta}.
	\end{equation*}
	Finally, given an enumeration $\xi_1,\dots,\xi_N$ of $\cN$, we define the Slater determinant
	\begin{equation*}
		\Psi:\bfxN\in\bbRdN \longmapsto (N!)^{-1/2}\det\{\varphi_{\xi_n}(x_m)\}_{1\leq n,m\leq N}.
	\end{equation*}
	The different length scales are illustrated in Figure~\ref{fig:trial_state}, alongside the set $\Omega$ defined below.
	
	To obtain an upper bound on the Hardy quotient $\kappa_N^{(d,d/2)}$, we derive an upper bound on the kinetic energy of $\Psi$, and a lower bound on its interaction energy. More specifically, our goal for the following two subsections is to prove that $\Psi$ satisfies
	\begin{equation}
		\label{eq:trial_state_kinetic}
		\sum_{i = 1}^N\langle\Psi,(-\Delta_i)^{d/2}\Psi\rangle \leq c_d^\TF\dfrac{N^2}{L^d}(1 + o(1))
	\end{equation}
	and
	\begin{equation}
		\label{eq:trial_state_interaction}
		\sum_{1 \leq i<j\leq N}\langle\Psi,\vert x_i - x_j\vert^{-d}\Psi\rangle \geq \dfrac{\vert\bbSd\vert}{2d}\dfrac{N^2}{L^d}(\ln N)(1 + o(1)),
	\end{equation}
	which, by taking $L,N\rightarrow\ii$ with $NL^{-d}$ fixed, establishes the claim \eqref{eq:main_result_limsup}.
	
	\subsection{Kinetic energy} We start with the identity
	\begin{equation}
		\label{eq:trial_state_kinetic_slater}
		\sum_{i = 1}^N\langle\Psi,(-\Delta_i)^{d/2}\Psi\rangle = \sum_{\xi\in\cN}\langle\varphi_\xi,(-\Delta)^{d/2}\varphi_\xi\rangle = \sum_{\xi\in\cN}\int_{\bbRd}\d{\zeta}\vert\zeta\vert^d\vert\widehat{\varphi_\xi}(\zeta)\vert^2.
	\end{equation}
	Then, we use that $\widehat{\varphi_\xi}(\zeta) = \widehat{\varphi_0}(\zeta - \xi)$ to rewrite the last integral as
	\begin{equation*}
		\int_\bbRd\d{\zeta}\vert\zeta\vert^d\vert\widehat{\varphi_\xi}(\zeta)\vert^2 = \int_\bbRd\d{\zeta}\vert \xi + \zeta\vert^d\vert\widehat{\varphi_0}(\zeta)\vert^2.
	\end{equation*}
	Next, we apply Minkowski's inequality (first for sums, then for integrals) and Plancherel's theorem to deduce
	\begin{equation*}
		\Big(\sum_{\xi\in\cN}\int_{\bbRd}\d{\zeta}\vert\zeta\vert^d\vert\widehat{\varphi_\xi}(\zeta)\vert^2\Big)^{1/d} \leq \Big(\sum_{\xi\in\cN}\vert\xi\vert^d\Big)^{1/d} + N^{1/d}\Vert\varphi_0\Vert_{\dot{H}^{d/2}}^{2/d}.
	\end{equation*}
	Out of these two terms, only the first contributes at leading order. Indeed, thanks to the elementary bound $\Vert\varphi_0\Vert_{\dot{H}^{d/2}}^2 \leq \Vert\varphi_0\Vert_{\dot{H}^d}$, the representation \eqref{eq:fractional_Laplacian_quadratic_form_integer_power}, and the fact that $\1_{\Lambda_L}\ast\chi_\ell$ is equal to $1$ inside $\Lambda_{L - \ell}$ and to $0$ outside $\Lambda_{L + \ell}$ (see Figure~\ref{fig:trial_state}), we have
	\begin{equation*}
		\Vert\varphi_0\Vert_{\dot{H}^{d/2}}^2 \leq \Vert\varphi_0\Vert_{\dot{H}^d} \lesssim L^{-1/2}\ell^{1/2 - d}.
	\end{equation*}
	Finally, the bound \eqref{eq:trial_state_kinetic} follows from the estimate
	\begin{equation*}
		\sum_{\xi\in\cN}\vert \xi\vert^d = \dfrac{\vert\bbSd\vert}{(2\pi)^d}\dfrac{L^d\kF^{2d}}{2d}(1 + o(1)) = c_d^\TF\dfrac{N^2}{L^d}(1 + o(1)),
	\end{equation*}
	which we rewrote using \eqref{eq:upper_bound_number_particles_fermi_ball}.
	
	\subsection{Interaction energy}
	
	Because $\Psi$ is a Slater determinant, we have the identity
	\begin{equation}
		\label{eq:upper_bound_interaction_energy}
		\sum_{1 \leq i<j\leq N}\langle\Psi,\vert x_i - x_j\vert^{-d}\Psi\rangle = \dfrac{1}{2}\iint_{\bbRd\times\bbRd}\dx\dy\dfrac{\rho(x)\rho(y) - \vert\gamma(x;y)\vert^2}{\vert x - y\vert^d},
	\end{equation}
	where
	\begin{equation*}
		\rho(x) = \sum_{\xi\in\cN}\vert\varphi_\xi(x)\vert^2 = L^{-d}N\1_{\Lambda_L}\ast\chi_\ell(x)
	\end{equation*}
	and
	\begin{equation*}
		\gamma(x;y) = \sum_{\xi\in\cN}\varphi_\xi(x)\overline{\varphi_\xi(y)} = L^{-d}\sqrt{\1_{\Lambda_L}\ast\chi_\ell}(x)\sqrt{\1_{\Lambda_L}\ast\chi_\ell}(y)\sum_{\xi\in\cN}e^{\ui \xi\cdot(x - y)}.
	\end{equation*}
	Notice that the integrand on the right-hand side of \eqref{eq:upper_bound_interaction_energy} is nonnegative. Consequently, we obtain a lower bound by restricting it to the smaller domain
	\begin{equation*}
		\Omega = \left\{(x,y)\in\Lambda_{L-\ell}\times\Lambda_{L-\ell}: \vert x - y\vert \geq \kF^{-1}\right\},
	\end{equation*}
	This set is illustrated in Figure~\ref{subfig:thermodynamic_box}.
	
	Set
	\begin{equation*}
		\cI_d(\varepsilon) = \iint_{\Lambda_1\times\Lambda_1}\dx\dy\dfrac{\1(\vert x - y\vert \geq \varepsilon)}{\vert x - y\vert^d}.
	\end{equation*}
	Then, using that $\1_{\Lambda_L}\ast\chi_\ell$ is equal to $1$ on $\Lambda_{L-\ell}$, we get
	\begin{equation*}
		\iint_\Omega\dfrac{\rho(x)\rho(y)}{\vert x - y\vert^d} = \dfrac{N^2}{L^d}(1 - \ell/L)^d\cI_d(\kF^{-1}(L - \ell)^{-1}).
	\end{equation*}
	Furthermore, an elementary computation gives
	\begin{equation*}
		\cI_d(\varepsilon) = \vert\bbSd\vert\ln\dfrac{1}{\varepsilon} + \cO(1)
	\end{equation*}
	as $\varepsilon \rightarrow 0$. Hence, in combination with \eqref{eq:upper_bound_number_particles_fermi_ball} and the fact that $\ell \ll L$, this implies
	\begin{equation*}
		\iint_\Omega\dfrac{\rho(x)\rho(y)}{\vert x - y\vert^d} = \vert\bbSd\vert\dfrac{N^2}{L^d}(\ln(\kF L))(1 + o(1)) = \dfrac{\vert\bbSd\vert}{d}\dfrac{N^2}{L^d}(\ln N)(1 + o(1)).
	\end{equation*}

	The only remaining step is to prove that the exchange contribution over $\Omega$ is negligible. For this, we notice that, because $\gamma$ is a rank-$N$ orthogonal projection, it satisfies $\Tr\gamma^2 = N$. Thus,
	\begin{equation*}
		\iint_\Omega\dx\dy\dfrac{\vert\gamma(x;y)\vert^2}{\vert x - y\vert^d} \leq \kF^d\Tr\gamma^2 \lesssim \dfrac{N^2}{L^d}.
	\end{equation*}
	Here, we used \eqref{eq:upper_bound_number_particles_fermi_ball}. This concludes the proof of the upper bound in Theorem~\ref{th:main_theorem}.
	
	\appendix
	
	\section{Fractional Leibniz rule: proof of Lemma~\ref{lemma:adaptive_smearing_leibniz_rule}}
		
	\label{app:factional_leibniz_rule}
		
	We will need the following estimate on Sobolev norms, which we took from \cite[Lemma 5]{KoeglerNam21}.
	
	\begin{lemma}[Comparison of Sobolev norms]
		\label{lemma:comparison_sobolev_norms}
		Let $d \geq 1$ and $0 < t < s$. Let $B_R$ be a ball of radius $R$ in $\bbRd$. Then, for any $\varphi\in H^s(B_R)$ and $\varepsilon >0$,
		\begin{equation*}
			R^{-2(s - t)}\Vert \varphi\Vert_{\dot{H}^t(B_R)}^2 - \varepsilon\Vert \varphi\Vert_{\dot{H}^s(B_R)}^2 \lesssim R^{-2s}\Vert \varphi\Vert^2_{L^2(B_R)}.
		\end{equation*}
		The implicit constant depends only on $d, s, t$ and $\varepsilon$.
	\end{lemma}
	
	In all that follows, the implicit constants depend on $d, s, \varepsilon$ and $\eta$.
	
	\subsection{Case $s = m$ with $m \in\{0,1,2,\dots\}$.}
	
	Let $g \in H^s(\bbRd)$ be fixed. We claim that, for all $\varepsilon > 0$,
	\begin{equation}
		\label{eq:sobolev_norm_leibniz_rule_integer}
		\Vert g\varphi\Vert_{\dot{H}^s} - (1 + \varepsilon)\sum_{\vert\bfalpha\vert = m}\dfrac{m!}{\bfalpha!}\Vert g\partial^\bfalpha\varphi\Vert^2 \lesssim \sum_{\vert\bfalpha\vert = m}\sum_{\bfbeta < \bfalpha}\Vert\partial^{\bfalpha - \bfbeta}g\partial^\bfbeta \varphi\Vert^2.
	\end{equation}
	First, recall from \eqref{eq:fractional_Laplacian_quadratic_form_integer_power} that
	\begin{equation*}
		\Vert g\varphi\Vert_{\dot{H}^s}^2 = \sum_{\vert\bfalpha\vert = m}\dfrac{m!}{\bfalpha!}\Vert\partial^\bfalpha(g\varphi)\Vert^2.
	\end{equation*}
	Now, we use the Leibniz formula
	\begin{equation}
		\label{eq:leibniz_formula}
		\partial^\bfalpha(g\varphi) = g\partial^\bfalpha \varphi + \sum_{\bfbeta < \bfalpha}{\bfalpha \choose \bfbeta}\partial^{\bfalpha - \bfbeta}g\partial^\bfbeta \varphi
	\end{equation}
	to find
	\begin{equation}
		\label{eq:leibniz_formula_squared}
		\vert\partial^\bfalpha(g\varphi)\vert^2 = g^2\vert\partial^\bfalpha \varphi\vert^2 + \Big\vert\sum_{\bfbeta < \bfalpha}{\bfalpha \choose \bfbeta}\partial^{\bfalpha - \bfbeta}g\partial^\bfbeta \varphi\Big\vert^2+ 2\Re\sum_{\bfbeta < \bfalpha}{\bfalpha \choose \bfbeta}(g\partial^{\bfalpha - \bfbeta}g)\overline{\partial^\bfalpha \varphi}\partial^\bfbeta \varphi.
	\end{equation}
	Here, given two multi-indices $\bfalpha$ and $\bfbeta$, the notation $\bfbeta < \bfalpha$ means $\bfbeta \neq \bfalpha$ with $\beta_i \leq \alpha_i$, for all $1 \leq i\leq d$, and
	\begin{equation*}
		{\bfalpha \choose \bfbeta} = \dfrac{\bfalpha!}{\bfbeta!(\bfalpha - \bfbeta)!}.
	\end{equation*}
	Thanks to the Cauchy--Schwarz inequality, the identity \eqref{eq:leibniz_formula_squared} becomes, for all $\varepsilon > 0$,
	\begin{equation*}
		\vert \partial^\bfalpha(g\varphi)\vert^2 - (1 + \varepsilon)g^2\vert\partial^\bfalpha \varphi\vert^2 \lesssim \sum_{\bfbeta < \bfalpha}\vert\partial^{\bfalpha - \bfbeta}g\vert^2\vert\partial^\bfbeta \varphi\vert^2,
	\end{equation*}
	Thus, the claim \eqref{eq:sobolev_norm_leibniz_rule_integer} follows by an integration.
	
	Next, we apply the bound \eqref{eq:sobolev_norm_leibniz_rule_integer} with $g = \chi_u$ and integrate over $u \in \bbRd$ using \eqref{eq:adaptive_smearing_normalisation} to find
	\begin{equation}
		\label{eq:sobolev_norm_leibniz_rule_smearing_integer}
		\int_{\bbRd}\du\Vert \chi_u\varphi\Vert_{\dot{H}^s}^2 - (1 + \varepsilon)\Vert \varphi\Vert_{\dot{H}^s}^2 \lesssim \sum_{\vert\bfalpha\vert = m}\sum_{\bfbeta < \bfalpha}\int_\bbRd\du\Vert\partial^{\bfalpha - \bfbeta}\chi_u\partial^\bfbeta \varphi\Vert^2.
	\end{equation}
	Denote by $B_u$ the ball centred at $u$ with radius $\eta\lambda(u)$. As a consequence of \eqref{eq:adaptive_smearing_normalisation}, \eqref{eq:adaptive_smearing_support_and_regularity} and Lemma~\ref{lemma:comparison_sobolev_norms}, we have the estimate
	\begin{equation*}
		\Vert\partial^{\bfalpha - \bfbeta}\chi_u\partial^\bfbeta \varphi\Vert^2 \lesssim \varepsilon\lambda(u)^{-d}\Vert \varphi\Vert_{\dot{H}^s(B_u)}^2 + \varepsilon^{-m + 1}\lambda(u)^{-d + 2s}\Vert \varphi\Vert_{L^2(B_u)}^2,
	\end{equation*}
	for any $\varepsilon > 0$. Finally, inserting this estimate into \eqref{eq:sobolev_norm_leibniz_rule_smearing_integer} and using \eqref{eq:adaptive_smearing_contraction} yields \eqref{eq:adaptive_smearing_leibniz_rule}, which concludes the proof of Lemma~\ref{lemma:adaptive_smearing_leibniz_rule} when $s = m$ with $m\in\{0,1,2,\dots\}$.
	
	\subsection{Case $s = m + \sigma$ with $m\in\{0,1,2,\dots\}$ and $0 < \sigma < 1$.}

	Let $g \in H^s(\bbRd)$ be fixed. First, we prove that, for all $0 < \varepsilon < 1$,
	\begin{multline}
		\label{eq:sobolev_norm_leibniz_rule_fractional}
		\Vert g\varphi\Vert_{\dot{H}^s}^2 - (1 + \varepsilon)\cC_{d,\sigma}\sum_{\vert\bfalpha\vert = m}\dfrac{m!}{\bfalpha!}\iint\dfrac{\Re[(\overline{\partial^\bfalpha \varphi(x)} - \overline{\partial^\bfalpha \varphi(y)})(g(x)^2\partial^\bfalpha \varphi(x) - g(y)^2\partial^\bfalpha \varphi(y))]}{\vert x - y\vert^{d + 2\sigma}}\\
		\lesssim \sum_{\vert\bfalpha\vert = m}\sum_{\bfbeta < \bfalpha}\iint\dfrac{\vert \partial^{\bfalpha - \bfbeta}g(x)\partial^\bfbeta \varphi(x) - \partial^{\bfalpha - \bfbeta}g(y)\partial^\bfbeta \varphi(y)\vert^2}{\vert x - y\vert^{d + 2\sigma}}\\
		+ \sum_{\vert\bfalpha\vert = m}\iint\dfrac{\vert g(x) - g(y)\vert^2}{\vert x - y\vert^{d + 2\sigma}}\vert\partial^\bfalpha \varphi(x)\partial^\bfalpha \varphi(y)\vert,
	\end{multline}
	where $\cC_{d,\sigma}$ is the same constant as in \eqref{eq:fractional_Laplacian_quadratic_form_general_power}. To prove \eqref{eq:sobolev_norm_leibniz_rule_fractional}, we start with the representation \eqref{eq:fractional_Laplacian_quadratic_form_general_power}, namely
	\begin{equation*}
		\Vert g\varphi\Vert_{\dot{H}^s}^2 = \cC_{d,\sigma}\sum_{\vert\bfalpha\vert = m}\dfrac{m!}{\bfalpha!}\iint_{\bbRd\times\bbRd}\dx\dy\dfrac{\vert \partial^\bfalpha(g\varphi)(x) - \partial^\bfalpha(g\varphi)(y)\vert^2}{\vert x - y\vert^{d + 2\sigma}}.
	\end{equation*}
	Next, we use the identity \eqref{eq:leibniz_formula} to get
	\begin{multline*}
		\vert\partial^\bfalpha(g\varphi)(x) - \partial^\bfalpha(g\varphi)(y)\vert^2 = \vert g(x)\partial^\bfalpha \varphi(x) - g(y)\partial^\bfalpha \varphi(y)\vert^2\\
		+ 2\Re(g(x)\overline{\partial^\bfalpha \varphi(x)} - g(y)\overline{\partial^\bfalpha \varphi(y)})\sum_{\bfbeta < \bfalpha}{\bfalpha \choose \bfbeta}(\partial^{\bfalpha - \bfbeta}g(x)\partial^\bfbeta \varphi(x) - \partial^{\bfalpha - \bfbeta}g(y)\partial^\bfbeta \varphi(y))\\
		+ \Big\vert\sum_{\bfbeta < \bfalpha}{\bfalpha \choose \bfbeta}(\partial^{\bfalpha - \bfbeta}g(x)\partial^\bfbeta \varphi(x) - \partial^{\bfalpha - \bfbeta}g(y)\partial^\bfbeta \varphi(y))\Big\vert^2.
	\end{multline*}
	After an application of the Cauchy--Schwarz inequality, this becomes, for all $\varepsilon > 0$,
	\begin{multline*}
		\vert\partial^\bfalpha(g\varphi)(x) - \partial^\bfalpha(g\varphi)(y)\vert^2 - (1 + \varepsilon)\vert g(x)\partial^\bfalpha \varphi(x) - g(y)\partial^\bfalpha \varphi(y)\vert^2\\
		\lesssim \sum_{\bfbeta < \bfalpha}\vert\partial^{\bfalpha - \bfbeta}g(x)\partial^\bfbeta \varphi(x) - \partial^{\bfalpha - \bfbeta}g(y)\partial^\bfbeta \varphi(y)\vert^2.
	\end{multline*}
	Therefore, the bound \eqref{eq:sobolev_norm_leibniz_rule_fractional} follows from the identity
	\begin{multline*}
		\vert g(x)\partial^\bfalpha \varphi(x) - g(y)\partial^\bfalpha \varphi(y)\vert^2 = \Re[(\overline{\partial^\bfalpha \varphi(x)} - \overline{\partial^\bfalpha \varphi(y)})(g(x)^2\partial^\bfalpha \varphi(x) - g(y)^2\partial^\bfalpha \varphi(y))]\\
		+ \vert g(x) - g(y)\vert^2\Re\overline{\partial^\bfalpha \varphi(x)}\partial^\bfalpha \varphi(y)
	\end{multline*}
	and an integration over $x,y\in\bbRd\times\bbRd$.
	
	Now, we apply \eqref{eq:sobolev_norm_leibniz_rule_fractional} to $g = \chi_u$ and integrate over $u\in\bbRd$. Using \eqref{eq:adaptive_smearing_normalisation} and the identity \eqref{eq:fractional_Laplacian_quadratic_form_general_power}, we see that the second term in the left-hand side equals $-(1 + \varepsilon)\Vert \varphi\Vert_{\dot{H}^s}^2$. Therefore,
	\begin{multline*}
		\int_\bbRd\du\Vert \chi_u\varphi\Vert_{\dot{H}^s}^2 - (1 + \varepsilon)\Vert \varphi\Vert_{\dot{H}^s}^2 \lesssim \sum_{\vert\bfalpha\vert = m}\int\du\iint\dfrac{\vert \chi_u(x) - \chi_u(y)\vert^2}{\vert x - y\vert^{d + 2\sigma}}\vert\partial^\bfalpha \varphi(x)\partial^\bfalpha \varphi(y)\vert\\
		+ \sum_{\vert\bfalpha\vert = m}\sum_{\bfbeta < \bfalpha}\int\du\iint\dfrac{\vert \partial^{\bfalpha - \bfbeta}\chi_u(x)\partial^\bfbeta \varphi(x) - \partial^{\bfalpha - \bfbeta}\chi_u(y)\partial^\bfbeta \varphi(y)\vert^2}{\vert x - y\vert^{d + 2\sigma}},
	\end{multline*}
	for all $\varepsilon > 0$. Next, we prove that, for any $\varepsilon > 0$,
	\begin{equation}
		\label{eq:sobolev_norm_leibniz_rule_fractional_claim_1}
		\int\du\iint\dfrac{\vert \chi_u(x) - \chi_u(y)\vert^2}{\vert x - y\vert^{d + 2\sigma}}\vert\partial^\bfalpha \varphi(x)\partial^\bfalpha \varphi(y)\vert - \varepsilon\Vert\varphi\Vert_{\dot{H}^s}^2 \lesssim \int\dfrac{\vert\varphi(x)\vert^2}{\lambda(x)^{2s}}
	\end{equation}
	and
	\begin{equation}
		\label{eq:sobolev_norm_leibniz_rule_fractional_claim_2}
		\int\du\iint\dfrac{\vert \partial^{\bfalpha - \bfbeta}\chi_u(x)\partial^\bfbeta \varphi(x) - \partial^{\bfalpha - \bfbeta}\chi_u(y)\partial^\bfbeta \varphi(y)\vert^2}{\vert x - y\vert^{d + 2\sigma}} - \varepsilon\Vert\varphi\Vert_{\dot{H}^s}^2 \lesssim \int\dfrac{\vert\varphi(x)\vert^2}{\lambda(x)^{2s}}.
	\end{equation}
	To this end, we denote by $B_u$ and $\tilde{B}_u$ the balls centred at $u$ with radii $\eta\lambda(u)$ and $2\eta\lambda(u)$, respectively.
	
	Regarding \eqref{eq:sobolev_norm_leibniz_rule_fractional_claim_1}, we claim that
	\begin{equation}
		\label{eq:sobolev_norm_leibniz_rule_fractional_claim_1_intermediate}
		\int\du\iint\dfrac{\vert \chi_u(x) - \chi_u(y)\vert^2}{\vert x - y\vert^{d + 2\sigma}}\vert\partial^\bfalpha \varphi(x)\partial^\bfalpha \varphi(y)\vert \lesssim \int\dfrac{\vert\partial^\bfalpha \varphi(x)\vert^2}{\lambda(x)^{2\sigma}}.
	\end{equation}
	As a consequence of \eqref{eq:adaptive_smearing_contraction}, the right-hand side is bounded by
	\begin{equation*}
		\int\dfrac{\vert\partial^\bfalpha\varphi(x)\vert^2}{\lambda(x)^{2\sigma}} \lesssim \int\du\lambda(u)^{-d - 2\sigma}\Vert\varphi\Vert_{\dot{H}^m(B_u)}^2.
	\end{equation*}
	Thus, \eqref{eq:sobolev_norm_leibniz_rule_fractional_claim_1} follows from an application of Lemma~\ref{lemma:comparison_sobolev_norms}. To prove \eqref{eq:sobolev_norm_leibniz_rule_fractional_claim_1_intermediate}, we use the Cauchy--Schwarz inequality to get
	\begin{equation}
		\label{eq:sobolev_norm_leibniz_rule_fractional_claim_1_intermediate_second}
		\iint\dfrac{\vert \chi_u(x) - \chi_u(y)\vert^2}{\vert x - y\vert^{d + 2\sigma}}\vert\partial^\bfalpha \varphi(x)\partial^\bfalpha \varphi(y)\vert \leq \iint\dfrac{\vert \chi_u(x) - \chi_u(y)\vert^2}{\vert x - y\vert^{d + 2\sigma}}\vert\partial^\bfalpha \varphi(x)\vert^2,
	\end{equation}
	and we split between
	\begin{equation*}
		\vert x - y\vert \geq \eta\lambda(x) \quad \textmd{and} \quad \vert x - y\vert \leq \eta\lambda(x).
	\end{equation*}
	In the first case, we use \eqref{eq:adaptive_smearing_measure} to deduce
	\begin{equation*}
		\int\du\vert \chi_u(x) - \chi_u(y)\vert^2 \lesssim 1,
	\end{equation*}
	whence \eqref{eq:sobolev_norm_leibniz_rule_fractional_claim_1_intermediate} readily follows.
	In the second case, we use that as a result of \eqref{eq:adaptive_smearing_support_and_regularity} and of the mean value theorem,
	\begin{equation*}
		\vert \chi_u(x) - \chi_u(y)\vert \lesssim \lambda(u)^{-d/2 - 1}\vert x - y\vert.
	\end{equation*}
	Combining this with \eqref{eq:adaptive_smearing_contraction} and the fact that the right-hand side of \eqref{eq:sobolev_norm_leibniz_rule_fractional_claim_1_intermediate_second} vanishes whenever both $x$ and $y$ are outside of $B_u$, we obtain \eqref{eq:sobolev_norm_leibniz_rule_fractional_claim_1_intermediate}.
	
	Moving on to \eqref{eq:sobolev_norm_leibniz_rule_fractional_claim_2}, we show that
	\begin{multline*}
		\iint\dfrac{\vert \partial^{\bfalpha - \bfbeta}\chi_u(x)\partial^\bfbeta \varphi(x) - \partial^{\bfalpha - \bfbeta}\chi_u(y)\partial^\bfbeta \varphi(y)\vert^2}{\vert x - y\vert^{d + 2\sigma}} \lesssim \lambda(u)^{-d - 2s + 2p}\Vert\varphi\Vert_{\dot{H}^p(\tilde{B}_u)}^2\\
		+ \lambda(u)^{-d -2m + 2p}\Vert\varphi\Vert_{\dot{H}^{p + \sigma}(\tilde{B}_u)}^2,
	\end{multline*}
	where $p = \vert\bfbeta\vert$. Hence, \eqref{eq:sobolev_norm_leibniz_rule_fractional_claim_2} follows by integrating over $u$ and using Lemma~\ref{lemma:extension_sobolev_spaces} just as we did for \eqref{eq:sobolev_norm_leibniz_rule_fractional_claim_1}. We make a distinction between
	\begin{equation*}
		(x,y) \in \tilde{B}_u\times \tilde{B}_u^\complement, \quad (x,y) \in \tilde{B}_u^\complement\times \tilde{B}_u \quad \textmd{and} \quad (x,y) \in \tilde{B}_u\times \tilde{B}_u.
	\end{equation*}
	The first two cases are easily dealt with using that $\chi_u$ vanishes on $\tilde{B}_u^\complement$. To treat the third case, we use
	\begin{multline*}
		\vert \partial^{\bfalpha - \bfbeta}\chi_u(x)\partial^\bfbeta \varphi(x) - \partial^{\bfalpha - \bfbeta}\chi_u(y)\partial^\bfbeta \varphi(y)\vert^2 \leq 2\vert\partial^{\bfalpha - \bfbeta}\chi_u(y)\vert^2\vert \partial^\bfbeta \varphi(x) - \partial^\bfbeta \varphi(y)\vert^2\\
		+ 2\vert\partial^\bfbeta \varphi(x)\vert^2\vert \partial^{\bfalpha - \bfbeta}\chi_u(x) - \partial^{\bfalpha - \bfbeta}\chi_u(y)\vert^2.
	\end{multline*}
	Both term are dealt with using \eqref{eq:adaptive_smearing_support_and_regularity}. For the first, we reconstruct the $\dot{H}^{p + \sigma}$ seminorm of $\varphi$, and for the second we use the following consequence of the mean-value theorem:
	\begin{equation*}
		\vert \partial^{\bfalpha - \bfbeta}\chi_u(x) - \partial^{\bfalpha - \bfbeta}\chi_u(y)\vert \lesssim \lambda(u)^{-d/2 - m + p - 1}\vert x - y\vert.
	\end{equation*}
	
	This completes the proof of Lemma~\ref{lemma:adaptive_smearing_leibniz_rule}.
	
	\section*{AI declaration}
	
	The author acknowledges the use of AI tools. All mathematical arguments and proofs in the final manuscript were checked and written by the author.
	
	\printbibliography

\end{document}